\documentclass[twocolumn]{aastex701}

\shorttitle{SNe Ia Classification with ML}
\shortauthors{Uno et al.}

\graphicspath{{./}{figures/}}
 
\usepackage{amsmath}
\usepackage{xcolor}

\begin{document}

\title{Identifying Two Branches behind Type Ia Supernovae with Unsupervised Machine Learning}

\author[orcid=0000-0002-6765-8988]{Kohki Uno}
\affiliation{Department of Astronomy and Columbia Astrophysics Laboratory, Columbia University, New York, NY, USA}
\affiliation{Department of Astronomy, Kyoto University, Kitashirakawa-Oiwake-cho, Sakyo-ku, Kyoto, 606-8502, Japan}
\email[show]{ku2204@columbia.edu}  

\author[0000-0003-2611-7269]{Keiichi Maeda}
\affiliation{Department of Astronomy, Kyoto University, Kitashirakawa-Oiwake-cho, Sakyo-ku, Kyoto, 606-8502, Japan}
\email{keiichi.maeda@kusastro.kyoto-u.ac.jp}

\author[0000-0001-5822-1672]{Mao Ogawa}
\affiliation{Department of Astronomy, Kyoto University, Kitashirakawa-Oiwake-cho, Sakyo-ku, Kyoto, 606-8502, Japan}
\email{mao.ogawa@kusastro.kyoto-u.ac.jp}

\begin{abstract}

While type Ia supernovae (SNe Ia) have been used as a powerful distance indicator to measure the expansion history of the Universe, their astrophysical nature remains incompletely understood. One important issue is how their observational diversities are related to different populations, which might affect the precision of cosmological distance measurements. In this work, we apply unsupervised machine learning (ML) -- UMAP with HDBSCAN clustering -- to 119 near-maximum-light SN Ia spectra. The analysis not only reproduces the known major spectroscopic classes, but also identifies previously-overlooked subpopulations within the conventional normal-velocity (NV) class: NV1 and NV2. NV1 is more concentrated in the inner regions of their hosts and preferentially occurs in late-type galaxies, sharing these environmental properties with high-velocity (HV) SNe, while NV2 is more widely distributed within their hosts and occurs across a broader range of host morphologies. The two subtypes also exhibit distinct $\Delta m_{15}$ distributions. These environmental and photometric properties are not used in the ML, providing independent evidence for the ML-identified subpopulations. Once mapped back onto the Branch diagram used in the classical classification scheme, NV1 and NV2 occupy distinct regions within the apparently continuous NV distribution. These findings suggest two possible sequences, HV--NV1 and 1991T--NV2--1991bg, leading us to speculate that these sequences are associated with their progenitors: single-degenerate and double-degenerate systems. Our findings provide new insight into the origin of SN Ia diversity, highlighting the power of unsupervised ML for astrophysical data analysis.

\end{abstract}


\section{Introduction}

Type Ia supernovae (SNe Ia) are thermonuclear explosions of white dwarfs (WDs), which are endpoints of stellar evolution of low-mass stars \citep[$\lesssim 8 {\rm ~M_{\odot}}$;][]{Maeda2022hxga}. Thanks to their homogeneous photometric properties, SNe Ia have been successfully used as cosmological standardizable candles \citep{Phillips1993ApJL,Phillips1999AJ}, leading to the discovery of the accelerated expansion of the Universe \citep{Riess1998AJ,Perlmutter1999ApJ}. SNe Ia show diversities in their spectral features, which are used for the SN Ia subtype classification \citep{Benetti2004MNRAS,Benetti2005ApJ,Wang2009ApJL}. 
This spectral diversity is also relevant to their use as distance indicators because the spectroscopically defined subtypes are associated with different luminosity properties; for example, the classical classification scheme divides SNe Ia into the 1991T-like, Branch-normal, and 1991bg-like classes \citep{Filippenko1992ApJL,Filippenko1992AJ}. This classification scheme forms a sequence of decreasing peak luminosity \citep{Phillips1993ApJL,Phillips1999AJ}, and provides a solid basis for the luminosity standardization \citep{Nugent1995ApJL}. 

The classification scheme has been extended, based on the specialists' efforts over decades. The `Branch diagram' \citep{Branch2006PASP,Branch2009PASP} is a well-established rule of thumb behind SNe Ia, which classifies SNe Ia into four subtypes based on the equivalent widths (EWs) of \ion{Si}{2} $\lambda 6355$ and \ion{Si}{2} $\lambda 5972$; it divides SNe Ia into the core-normal (CN), broad-line (BL), shallow-silicon, and cool classes, with the latter two broadly corresponding to the classical 1991T-like and 1991bg-like SN Ia subclasses, respectively. A complementary classification uses the velocity of the Si lines as measured by the Doppler shift with respect to their rest wavelengths \citep{Benetti2004MNRAS,Benetti2005ApJ,Wang2009ApJL,Foley2011ApJ}; the normal-velocity (NV) and high-velocity (HV) classes are defined by the Si velocity of $\lesssim 12000{\rm ~km~s^{-1}}$ and $\gtrsim 12000{\rm ~km~s^{-1}}$, respectively. Because broader \ion{Si}{2} absorption tends to be associated with higher line velocities, the NV and HV classes are largely overlapping with the CN and BL classes, respectively, in the Branch classification.

Understanding the relation between the NV and HV classes is an important issue not only in understanding the physical origin of SNe Ia, but also in applying SNe Ia to the cosmological measurement with higher precision than currently employed as they may have an offset in the peak luminosity \citep{Wang2009ApJL,Foley2011ApJ,Maeda2011MNRAS}. Indeed, the mutual relation between NV and HV SNe has been controversial; while their spectral difference can be understood as a viewing angle effect based on the same explosion configuration pointing to the same population \citep{Maeda2010ApJ,Maeda2010Nature}, it has also been reported that HV SNe tend to emerge at a location closer to the center of their host galaxies than NV SNe pointing to different populations \citep{Wang2013Sci}. This apparent contradiction may indeed be naturally solved if there could be two populations within the NV (or CN) class, where one overlaps with the HV class, while the other is distinct \citep{Kawabata2020ApJ, Li2021ApJ}. The luminosity difference between NV and HV SNe may indeed be linked to the environmental difference; for example, the peak luminosity is dependent on the mass of the host galaxy after the standardization \citep{Sullivan2010MNRAS}.

One issue in the classical classification scheme(s) is that the criteria for different subclasses are largely based on our subjectivity and experience, leading to two potential problems: (1) subclasses of SNe having `transitional' properties may be interchangeable depending on the (possibly biased) experience of researchers, and more importantly, (2) this may limit our ability to find new populations as the classification is guided by the experience accumulated by previous studies. A powerful new direction to overcome these obstacles is machine learning (ML). In particular, so-called unsupervised ML has been playing an important role in classifying and labeling a large dataset, since unsupervised ML does not require pre-labeled data. Indeed, recently, unsupervised ML schemes, such as principal component analysis \citep[PCA;][]{jolliffe2002PCA} or t-SNE \citep{van2008tsne}, are becoming popular in astrophysical data analyses \citep[e.g.,][]{Ishida2013MNRAS,Traven2017ApJS}. In addition, the clustering algorithms, e.g., k-means \citep{LloydIEEEkmean}, DBSCAN \citep{Ester1996density}, and GMM \citep{fraley2002model} have been developing quickly, which helps us interpret the results of the ML. These new developments provide us with new opportunities to find overlooked classifications and correlations behind the input data.

This Letter revisits the classical spectroscopic classification of SNe Ia through unsupervised ML clustering, identifying previously-overlooked subpopulations within the Branch classification. In Section~\ref{sec:methods}, we summarize our data selection and ML analysis. In Section~\ref{sec:results}, we present the clustering results and independent observational validation of the identified subpopulations. Section~\ref{sec:discussion_and_conclusions} discusses the implications for SN Ia progenitor systems, explosion channels, and cosmological applications, and closes with our conclusions. Detailed methods are provided in the Appendix.

\section{Methods} \label{sec:methods}

In this work, we use 119 spectra of SNe Ia near maximum light ($-2.5$ day $<t<$ 2.5 day) taken from the Center for Astrophysics (CfA) Supernova Data Archive \citep{Jha2006AJ_131_527J, Matheson_2008_AJ_135_1598M, Blondin_2012_AJ_143_126B} and the Berkeley Supernova Database \citep{Silverman_2012_MNRAS_425_1789S, Stahl_2020_MNRAS_492_4325S}. We select one spectrum per SN, choosing the spectrum closest to maximum light. The selected dataset includes 75 SNe in the NV class, 21 SNe in the HV class, 9 SNe in the 1991T-like class, 8 SNe in the 1991bg-like class, and 6 peculiar SNe Ia, which are labeled by previous studies \citep[][for details, see Appendix~\ref{app:data_selection}]{Wang2009ApJL,Wang2013Sci}. For the subsequent analysis, we adopt the wavelength range from $5100$ to $6450$ {\AA} because it contains the \ion{Si}{2} features used in the classical Branch classification, as well as the \ion{S}{2} feature, which is another important spectroscopic signature of SNe Ia. After correcting for redshift, resampling onto a common, uniformly spaced wavelength grid, and normalizing the fluxes (for details, see Appendix~\ref{app:data_preprocessing}), each spectrum consists of 675 data points within this range.

We apply Uniform Manifold Approximation and Projection \citep[UMAP;][for details, see Appendix~\ref{app:UMAP}]{McInnes2018UMAP}, a nonlinear dimension reduction method, to the 675-dimensional spectral data. Unlike linear PCA, UMAP is capable of capturing nonlinear structure, and can therefore provide a more informative representation of the spectral diversity. In this work, the spectra are embedded into a two-dimensional space. In a UMAP embedding, objects with similar features are mapped to nearby places. Then, we further apply a density-based clustering algorithm, HDBSCAN \citep[][for details, see Appendix~\ref{app:HDBSCAN}] {Campello2013density,Malzer2020hybrid}, to the results of UMAP. The algorithm automatically determines density-connected groups without requiring the number of clusters or the boundaries of the previously established classes in advance.

\section{Results} \label{sec:results}

\begin{figure*}[htbp]
\plotone{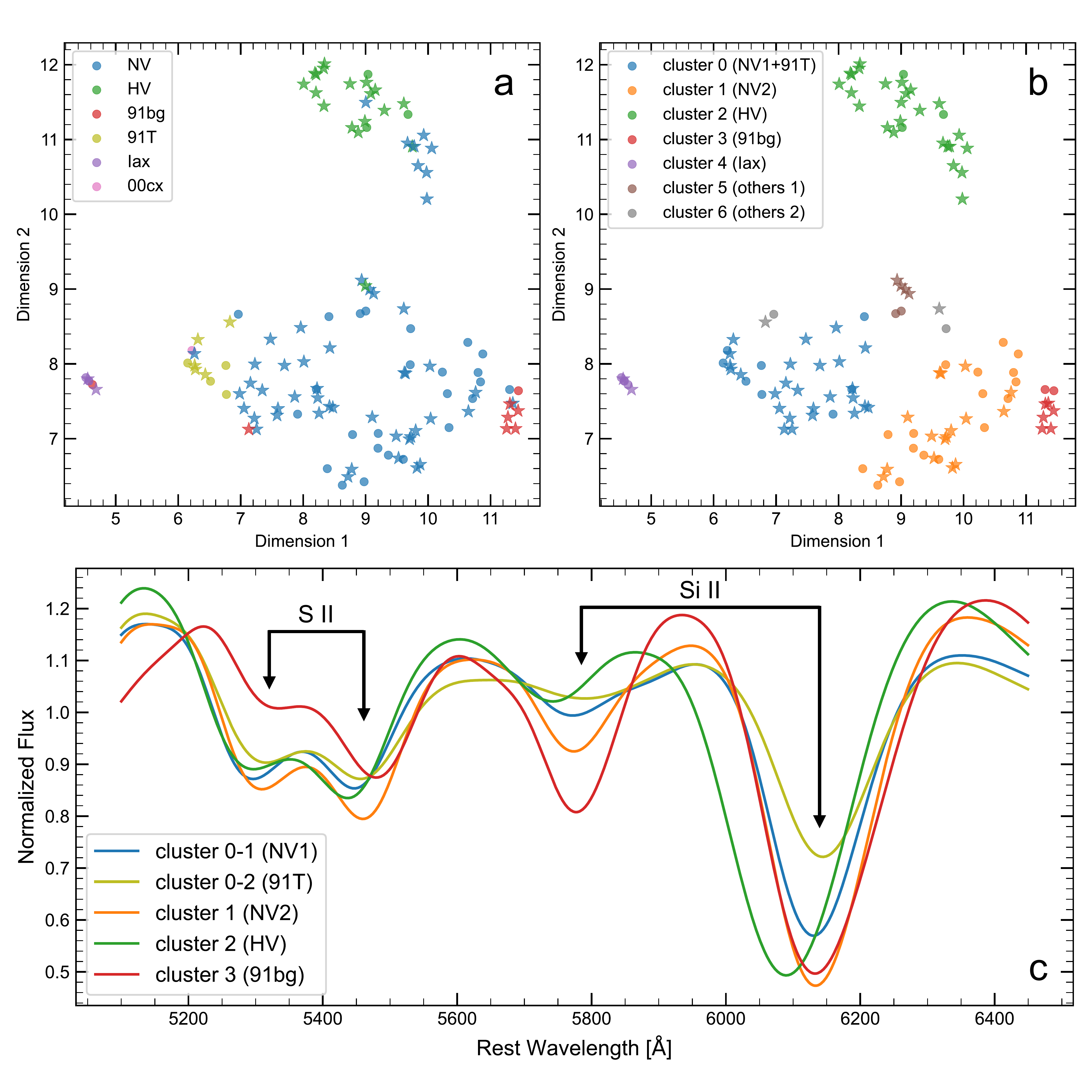}
\caption{
Clustering with UMAP and HDBSCAN.
Panel (a): Two-dimensional plot of the dimension reduction result with UMAP for the spectral dataset. We set the UMAP hyperparameter \texttt{n\_neighbors} to 12. Each point corresponds to each object. The points are color-coded by their subtypes labeled by previous studies. The distance from the center of its host galaxy is categorized into two cases; the star symbols are SNe in the inner region ($R_{\rm sn}/R_{\rm gal} < 0.7$), while the circle symbols are those in the outer region ($R_{\rm sn}/R_{\rm gal} > 0.7$). Different subtypes are localized in different places in this plot, which suggests that the dimension reduction reproduces the Branch classification.
Panel (b): HDBSCAN clustering results obtained in the same two-dimensional UMAP space shown in panel (a). The clusters identified by HDBSCAN are shown in different colors. We set the HDBSCAN hyperparameter \texttt{cse} to 0.475. The symbols have the same meaning as in panel (a). The identified clusters are clearly separated, and the objects previously classified as NV SNe Ia are divided into two clusters, which we refer to as NV1 and NV2.
Panel (c): Mean spectra of some of the main clusters. NV1 shows a shallower \ion{Si}{2} feature as well as a higher-velocity (more blue-shifted) \ion{S}{2} feature than NV2 (see also Figure~\ref{fig:ex5} and Appendix~\ref{app:mean_spec}).
}
\label{fig:1}
\end{figure*}

Figure~\ref{fig:1}a shows that SNe with the same label in the `original' classification are indeed localized in similar regions, which implies that UMAP can automatically extract characteristic spectral information underlying the Branch scheme, despite using neither the pre-existing labels nor prior knowledge of the established SN Ia classification scheme. This result is consistent with previous ML approaches, which tested whether the established spectroscopic subclasses could be recovered \citep{Sasdelli2016}, or examined how probabilistic groups derived from selected observables correspond to the known classes \citep{Burrow_2020_ApJ_901_154}. In contrast, UMAP uses the full spectral information over the adopted wavelength range, without explicitly selecting particular spectral features or assigning predefined weights to the Si and S lines. It can therefore provide a data-driven extension of the empirical Branch classification by identifying additional spectral variations that are not fully encoded in it. The UMAP axes are defined by nonlinearly coupled spectral properties, and it is difficult to establish clear correspondences between the UMAP axes and physical quantities. However, since the 1991T--normal--1991bg sequence along the Phillips relation aligns with Dim1 and the HV class is isolated along Dim2, it is likely that Dim1 and Dim2 are dominated by the temperature- and velocity-related spectral variations, respectively (see also Appendix~\ref{app:UMAP_with_PCA} and Figure~\ref{fig:ex3}).

The analysis further shows the power of a data-driven, label-independent characterization of the spectral diversity. In Figure~\ref{fig:1}a, it is seen that some SNe having different labels in the original classification are mixed, as highlighted by some NV SNe being closely located to HV SNe. The result indicates that UMAP extracts the spectral information in a slightly different manner than the classification based on the Branch diagram, without prior criteria for the classification and grouping previously imposed by human inspection and experience. 

HDBSCAN classifies the UMAP results into six clusters. It is seen in Figure~\ref{fig:1}b that the clustering result is largely consistent with the original classifications, with some remarkable differences: (1) The clustering method clearly identifies the 1991bg-like and peculiar (Iax) subtypes. (2) While essentially all the HV SNe are categorized into the same cluster, the opposite is not the case; a fraction of NV SNe are grouped in the same cluster with the HV subtype. (3) Finally and most interestingly, the 1991T-like and NV subtypes are merged, and further a part of the NV class is clearly divided into two subtypes (i.e., the `yellow' points in Figure~\ref{fig:1}a merge into the `blue' points in Figure~\ref{fig:1}b; the `blue' points in Figure~\ref{fig:1}a are divided into `blue' and `orange' points in Figure~\ref{fig:1}b which are termed clusters `NV1+91T' and `NV2', respectively). 

Note that a possible concern may be raised on the uniqueness of the ML classification; the unsupervised ML classification scheme involves the tuning of the so-called hyperparameter. Indeed, the clusters of 1991T-like and 1991bg-like SNe are unstable (see Figures~\ref{fig:ex2} and \ref{fig:ex4}): 1991T-like SNe are sometimes separated from NV SNe as an isolated cluster, but are not always so, depending on the choice of the hyperparameter. The same situation is found for 1991bg-like SNe. Given that the 1991T-like and 1991bg-like SNe are well-established classes based on previous studies \citep{Filippenko1992ApJL,Filippenko1992AJ}, we hereafter treat them separately from the NV1 and NV2 subtypes. Fortunately, this is not the case for the populations of main interest in the present work; the overall behavior of the NV1, NV2, and HV subtypes is not affected by the choice of the hyperparameter (for details, see Appendix~\ref{app:ML}). 

As for point (3), previously, the Branch diagram and other classification schemes have never picked up the subtypes behind the NV class. This motivates us to investigate whether this is just reflecting small variations within an intrinsically same population; if so, it may be regarded as refinement in the classification scheme, rather than the identification of physically distinct populations. For this purpose, the best way is to examine whether the candidate populations differ in external observational features, which is independent from properties used in the ML classification and clustering analysis (see Appendix~\ref{app:cluster_characterization}).

%%%%%%%%%%%%%%%%%%%%%%%%%%%%%%%%%%%%%%%%%%%%%%%%%%%%%%%%%%%%%%%%%%%%%%%%%%%%%%%
%%%%%%%%%%%%%%%%%%%%%%%%%%%%%%%%%%%%%%%%%%%%%%%%%%%%%%%%%%%%%%%%%%%%%%%%%%%%%%%

\subsection{NV1 versus NV2}
\begin{figure*}[htbp]
\plotone{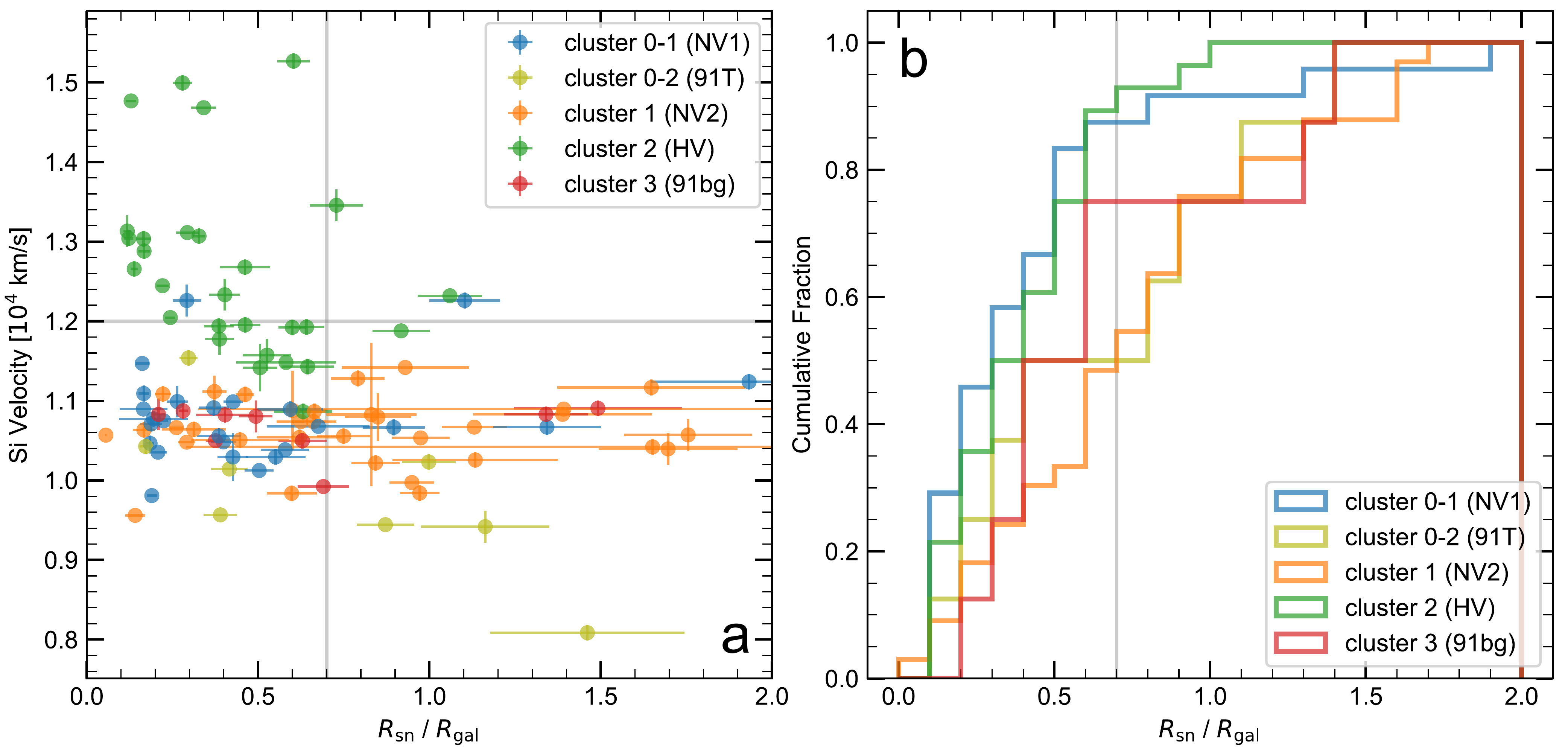}
\caption{
Host environment of each cluster.
Panel (a): Relations between the Si velocity and the SN relative separation from the host core, $R_{\rm sn}/R_{\rm gal}$ (defined in Appendix~\ref{app:Rsn_Rgal}). The gray horizontal line shows $12000{\rm ~km~s^{-1}}$. The gray vertical line shows $R_{\rm sn}/R_{\rm gal} = 0.7$. The points are color-coded based on the clustering labels. 
Panel (b): Cumulative fraction of each cluster. A two-sample K--S test rejects the hypothesis that NV2 is drawn from the same distribution as either NV1 or HV ($p < 0.05$ in both cases), while the NV1 and HV distributions are statistically indistinguishable.
}
\label{fig:2}
\end{figure*}

We indeed find such an observational property -- the local environments of the SNe. Figure~\ref{fig:2} shows the separation between the SN location and the host-galaxy center as normalized by the galaxy radius along the SN direction: $R_{\rm sn}/R_{\rm gal}$. We find that SNe in the NV1 subtype are substantially more concentrated in the inner regions of their host galaxies, particularly at $R_{\rm sn}/R_{\rm gal} < 0.7$, than those in the NV2 subtype (Figures~\ref{fig:1}b and \ref{fig:2}). Note that this scale is significantly larger than the bulge, which accounts for $\sim 10\%$ of the galaxy area. The cumulative distributions in Figure~\ref{fig:2}b yield a Holm-adjusted Kolmogorov--Smirnov (K--S) test probability of $p\approx0.001$ for the comparison between NV1 and NV2. Hereafter, all $p$-values are Holm-adjusted K--S probabilities (see also Table~\ref{tab:ex2}).

%%%%%%%%%%%%%%%%%%%%%%%%%%%%%%%%%%%%%%%%%%%%%%%%%%%%%%%%%%%%%%%%%%%%%%%%%%%%%%%
%%%%%%%%%%%%%%%%%%%%%%%%%%%%%%%%%%%%%%%%%%%%%%%%%%%%%%%%%%%%%%%%%%%%%%%%%%%%%%%

\begin{figure}[htbp]
\plotone{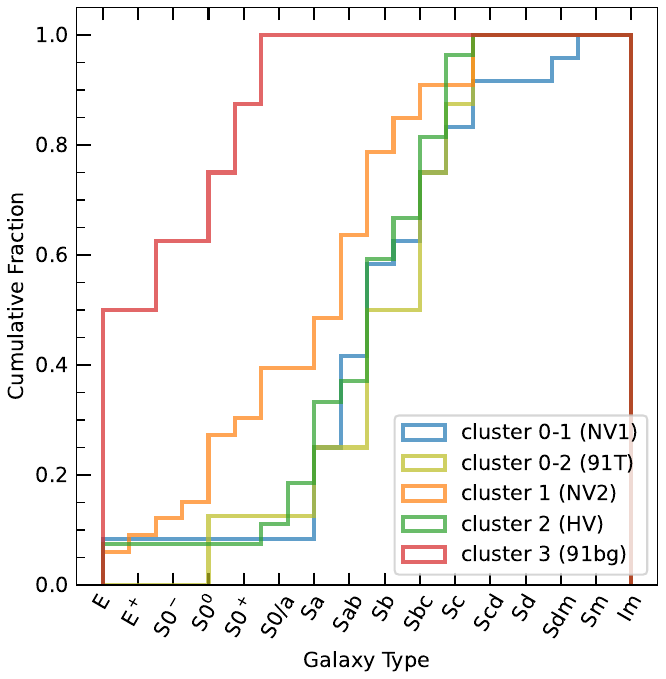}
\caption{
Host galaxy types of each cluster.
The distribution of the host galaxy types following the de Vaucouleurs classification scheme. The classification is based on the morphological type codes obtained from HyperLeda, and the codes are mapped to the de Vaucouleurs galaxy types (see Appendix~\ref{app:host_galaxy} for details). Both the NV1 and HV subtypes predominantly occur in late-type galaxies, while the NV2 subtype is found across all types of galaxies ranging from early to late-type galaxies. These distributions support our conclusion that the HV--NV1 and NV2 subtypes originate from different populations. 
}
\label{fig:3}
\end{figure}

The distinction between NV1 and NV2 is further supported by their host-galaxy morphologies. Figure~\ref{fig:3} shows that the NV1 subtype is preferentially found in late-type galaxies, whereas the NV2 subtype is uniformly distributed across all galaxy types. Because neither the SN positions nor the host-galaxy morphologies were used to construct the clusters, these results provide complementary environmental evidence that the two subtypes identified by the spectral ML analysis are associated with different host environments.

%%%%%%%%%%%%%%%%%%%%%%%%%%%%%%%%%%%%%%%%%%%%%%%%%%%%%%%%%%%%%%%%%%%%%%%%%%%%%%%
%%%%%%%%%%%%%%%%%%%%%%%%%%%%%%%%%%%%%%%%%%%%%%%%%%%%%%%%%%%%%%%%%%%%%%%%%%%%%%%

\begin{figure*}[htbp]
\plotone{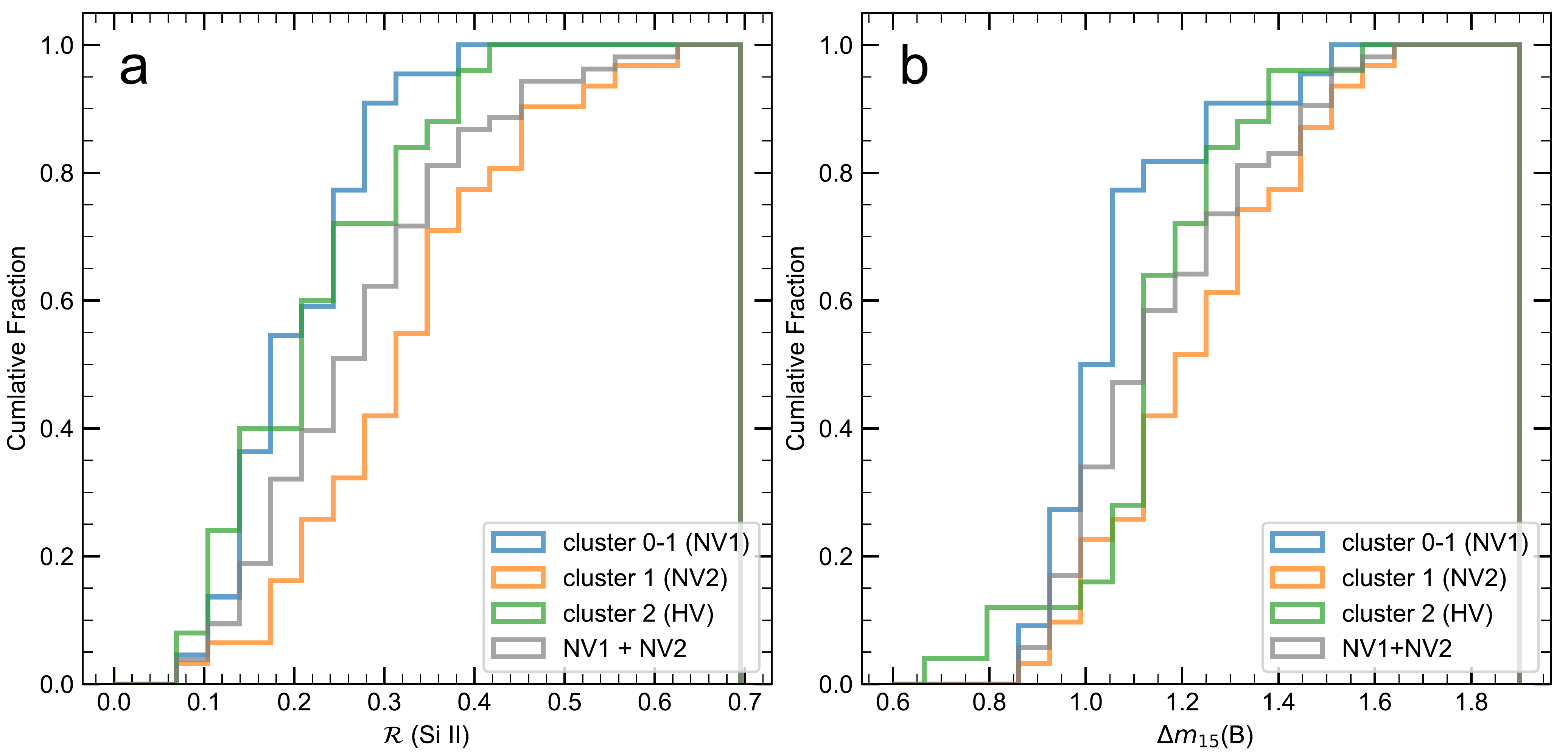}
\caption{
Cumulative fraction of the SN Ia sample.
Panel (a): Cumulative fraction of $\mathcal{R} ({\rm Si~II})$.
The parameter $\mathcal{R} ({\rm Si~II})$ is a line strength ratio between \ion{Si}{2} $\lambda 5972$ and $\lambda 6355$, which is described in Appendix~\ref{app:R_si}. The blue, orange, and green lines represent the distribution of $\mathcal{R} ({\rm Si~II})$ of the NV1, NV2, and HV subtypes, respectively. The gray line shows the total distribution of the NV1 and NV2 classes when combined. The K--S test rejects the hypothesis that NV1 and NV2 share the same $\mathcal{R} ({\rm Si~II})$ distribution ($p < 0.05$), while it does not reject the same hypothesis for NV1 versus HV sample.
Panel (b): Cumulative fraction of $\Delta m_{15}$.
The same as panel (a), but for $\Delta m_{15}$, where $\Delta m_{15}$ is the magnitude decline rate in 15 days after the peak. The data are taken from \citet{Wang2009ApJL} and the CfA database, and are listed in Table~\ref{tab:ex1}. Note that $\Delta m_{15}$ values are not available for 14 of the original 119 objects in the sources. These are excluded from the cumulative plot and the related statistical analyses. Because they represent only a small fraction of the sample, the effects on our discussion are negligible. For $\Delta m_{15}$, the K--S test rejects the same-distribution hypothesis both for NV1 versus NV2 and for NV1 versus HV ($p < 0.05$ in both cases).
}
\label{fig:4}
\end{figure*}

Furthermore, the two subtypes also show different photometric properties. Once the conventional NV class is divided into NV1 and NV2, their $\Delta m_{15}$ distributions differ significantly, with $p\approx0.001$ (Figure~\ref{fig:4}b). Since the photometric information was not used in the ML analysis, this difference provides additional independent evidence that NV1 and NV2 are photometrically distinct. Interestingly, this difference becomes apparent only after the NV1 and NV2 subtypes are identified through the spectral ML analysis; $\Delta m_{15}$ alone has not distinguished between them.

%%%%%%%%%%%%%%%%%%%%%%%%%%%%%%%%%%%%%%%%%%%%%%%%%%%%%%%%%%%%%%%%%%%%%%%%%%%%%%%
%%%%%%%%%%%%%%%%%%%%%%%%%%%%%%%%%%%%%%%%%%%%%%%%%%%%%%%%%%%%%%%%%%%%%%%%%%%%%%%

Finally, we have investigated the distribution of the spectral indicator $\mathcal{R} ({\rm Si~II})$, defined as the line-strength ratio of \ion{Si}{2} $\lambda$5972 and $\lambda$6355 (Figure~\ref{fig:4}a). This ratio has been proposed as a spectroscopic indicator of SN Ia luminosity and light-curve decline rate \citep{Nugent1995ApJL}. The NV1 and NV2 subtypes show significantly different distributions, with $p\approx0.001$. Unlike the environmental and photometric properties, however, $\mathcal{R}({\rm Si~II})$ is measured from the same spectra used in the ML analysis. We therefore regard this result as a characterization of the spectral-photometric differences between the ML-defined subtypes, rather than as an additional independent validation of the ML result.

The environmental and photometric differences, which are based on observables not used in the ML analysis, indicate that NV1 and NV2 are not merely minor variations within a homogeneous NV class or an artifact of false tears in the UMAP embedding (see Appendix~\ref{app:UMAP}). Instead, NV1 and NV2 represent observationally distinct subtypes.

\subsection{NV1 versus HV}
We next focus on the relation between the NV1 and HV subtypes. Previous studies have reported that HV SNe are preferentially concentrated toward the inner regions of their host galaxies \citep{Wang2013Sci}. This environmental property closely resembles that found here for the NV1 subtype, raising the possibility of a physical relation between the two groups. Indeed, the SN-location distributions of NV1 and HV SNe show no statistically significant difference in the present sample (Figure~\ref{fig:2}). Furthermore, their host-galaxy morphology distributions are also similar, with both groups preferentially occurring in late-type galaxies (Figure~\ref{fig:3}). On the other hand, their photometric properties are not identical. NV1 and HV occupy different ranges in $\Delta m_{15}$, with $p\approx0.008$ (Figure~\ref{fig:4}b). NV1 and HV are therefore photometrically distinct groups that nevertheless share similar host-environment properties.

Although the concentration of HV SNe toward the inner regions of their host galaxies has been reported, their broader dependence on host-galaxy properties remains observationally unsettled. Some studies find that HV SNe are concentrated in more massive hosts \citep{Pan_2015_MNRAS_446_354P, Pan_2020_ApJ_895L_5}, while a volume-limited analysis finds no such host-mass preference \citep{Burgaz_2025_AA_694A_13B}, and others report that HV SNe Ia show a galactic-center concentration but no dependence on global host properties \citep{Nugent2023arXiv230410601N}. Given these mixed observational results, our approach identifies the NV1 population directly from the spectral data and only then examines its environment, thereby offering a complementary perspective on the origin of HV SNe Ia.

\subsection{The two sequences within the previous classification scheme}

To further investigate what spectral features are judged by the ML scheme as critical, we examine the characteristic spectral features in each sub-cluster; the mean spectra of the main subtypes identified by the clustering analysis are shown in Figure~\ref{fig:1}c. This exercise indicates that the characteristic spectral features are indeed understandable by visual inspection (once we know them as supervised by the results of the unsupervised ML). The mean spectrum of HV SNe shows a high velocity in the \ion{Si}{2} lines, and that of 1991bg-like SNe shows shallow absorption in the \ion{S}{2} lines as compared to the \ion{Si}{2} lines; these are fully consistent with previous understanding. It is clearly seen that the \ion{Si}{2} feature in the NV1 subtype is shallower than that in the NV2 subtype. Despite similar \ion{Si}{2} velocities in the NV2 and NV1 subtypes, the \ion{S}{2} feature seen in the NV1 subtype is faster than that seen in the NV2 subtype; the NV1 subtype may thus have an intermediate spectral property between the HV and NV2 subtypes. Interestingly, the HV and NV1 subtypes are clearly distinguishable in the spectral features despite sharing the common environmental properties, with the striking difference seen in the Si line velocities; the high velocity in the HV subtype and the low velocity in the NV1 subtype (as in the classical classification scheme). Namely, the NV1 subtype may be regarded to be a low-velocity analog of the HV subtype, while the NV2 subtype is distinct from these populations. These spectral trends motivate us to raise the possibility that the 1991T-like, NV2, and 1991bg-like subtypes constitute part of one sequence described by the Phillips relation, while the NV1 and HV subtypes constitute another.

\begin{figure*}[htbp]
\plotone{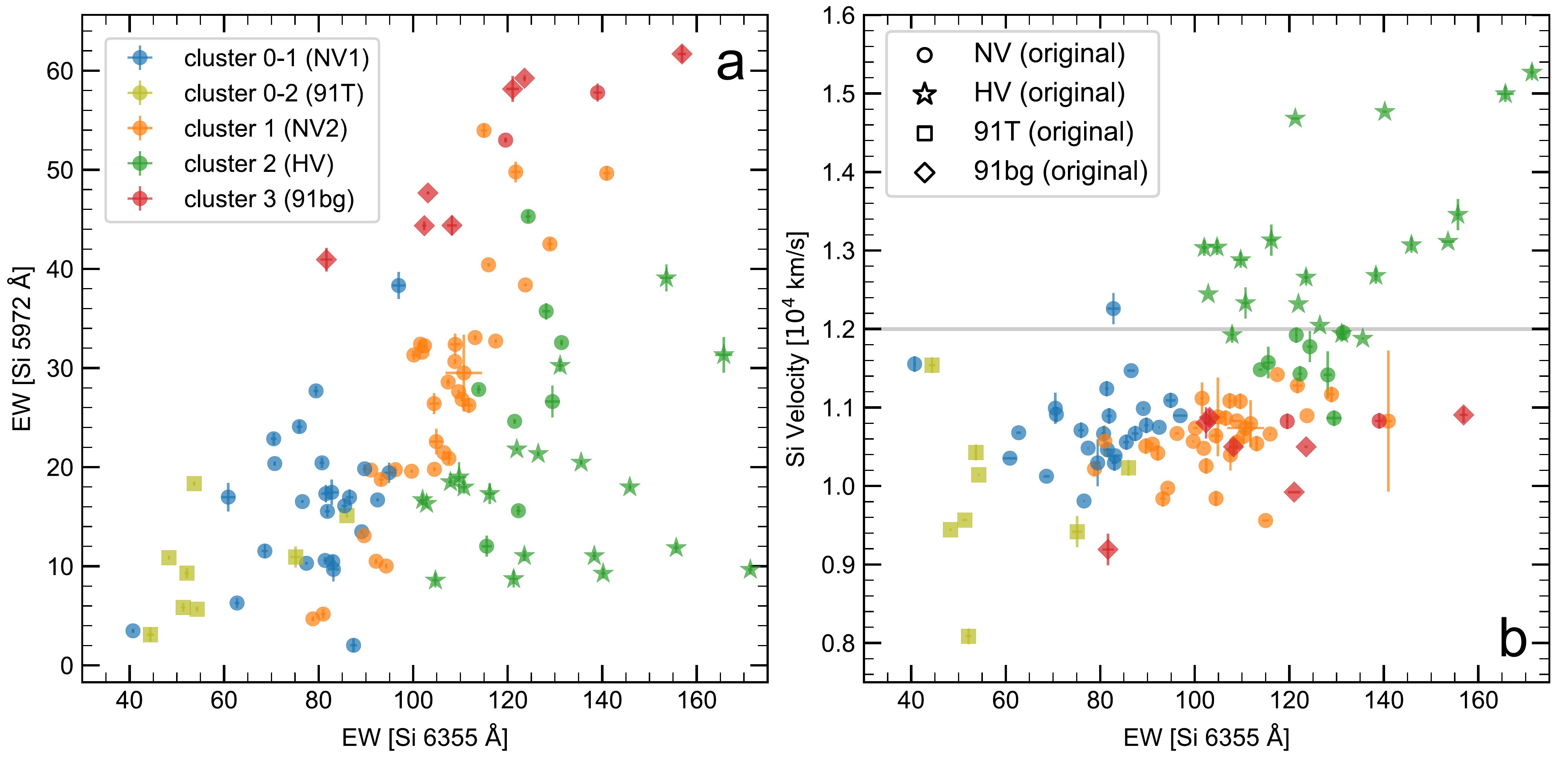}
\caption{
Classification diagrams.
Panel (a): Branch diagram color-coded by the new labels based on the results of the clustering analysis. The symbols correspond to the previous labels. The new labels based on the clustering are indeed separated on the Branch plane in a continuous manner.
Panel (b): Relations between the velocity and EW of \ion{Si}{2} $\lambda 6355$. The gray horizontal line shows $12000{\rm ~km~s^{-1}}$. The conventional HV class is defined solely by the Si velocity, with a threshold set at $\sim 12000{\rm ~km~s^{-1}}$. Our result indicates that the \ion{Si}{2} EW, in addition to the velocity, helps to separate the HV class. Indeed, the newly-labeled HV type is also more distinctly separated on the Branch plane. The EWs are measured as described in Appendix~\ref{app:R_si}.
}
\label{fig:5}
\end{figure*}

Now with the new sub-populations revealed by the ML analysis, we come back to their relations to the original classification scheme. Figure~\ref{fig:5}a shows the Branch diagram relabeled by the clustering results. The newly classified subtypes are indeed well separated on the Branch diagram. The new subtypes, the NV1 and NV2 subtypes, are separated with zonal distribution for each. In previous studies, the two subtypes were not distinguished since the two subtypes are in close proximity to each other. 

The diagram shows that the NV1 subtype has a smaller EW of \ion{Si}{2} $\lambda 6355$ than the NV2 subtype, as seen in the mean spectra. Figure~\ref{fig:5}a suggests that the two possible sequences we introduced above, i.e., the 1991T--NV2--1991bg and HV--NV1 sequences, appear to intersect each other, which is further strengthened if we consider the possible contamination of 1991T-like SNe into the NV1 class as limited by the stability of the ML classification. This `mixed' distribution probably prevented finding these two sequences in the previous studies. Figure~\ref{fig:5}b, introducing the Si line velocity in the vertical axis, also shows that there might be two sequences; the 1991T--NV2--1991bg sequence is essentially along the increasing EW while the Si velocity is not substantially changed; the HV--NV1 sequence runs through a diagonal direction in this plot, with the increasing trend both in the EW and Si velocity toward the HV subtype. As such, they merge in the `NV' region.

%%%%%%%%%%%%%%%%%%%%%%%%%%%%%%%%%%%%%%%%%%%%%%%%%%%%%%%%%%%%%%%%%%%%%%%%%%%%%%%
%%%%%%%%%%%%%%%%%%%%%%%%%%%%%%%%%%%%%%%%%%%%%%%%%%%%%%%%%%%%%%%%%%%%%%%%%%%%%%%

\section{Discussion and Conclusions} \label{sec:discussion_and_conclusions}

The results presented in the previous sections suggest a possible two-sequence structure within the conventional classification scheme: the HV--NV1 sequence and the 1991T--NV2--1991bg sequence. A broadly similar discussion has also been suggested from the analysis of very-early-phase spectra \citep{Ogawa2023ApJ}. The similar host-galaxy morphologies and SN-location distributions of the HV and NV1 subtypes indicate that their progenitors preferentially arise from similar environments. Although we cannot formally exclude the possibility that they represent unrelated physical populations occurring in similar environments, nor that the HV class itself contains substructure, we favor a simpler and more straightforward working hypothesis -- HV and NV1 SNe arise from a potentially common progenitor population and explosion channel, while diversity in the explosion properties produces their distinct spectroscopic and photometric signatures. On the other hand, the 1991T--NV2--1991bg sequence spans a broad range of both environmental and photometric properties. The two candidate sequences may preferentially trace relatively `young' and `old' progenitor populations \citep{Mannucci2006MNRAS}. We note that dividing the two sequences into `young' and `old' might be an oversimplification, as this separation refers only to their `average' evolutionary timescales. Each population likely spans a range of ages depending on the initial masses of the progenitor systems, and some members of the (overall) `old' population can indeed be younger than the average age of the `young' populations (e.g., which could apply to the 1991T-like subclass). 

The two leading progenitor scenarios toward an SN Ia explosion are an accreting WD \citep[so-called single degenerate scenario;][with the shorter characteristic timescale]{Whelan1973ApJ,Nomoto1982ApJ} and merging binary WDs \citep[the double-degenerate scenario;][with wider diversity of exploding masses and timescales]{Webbink1984ApJ,Iben1984ApJS}. These two channels have been suggested to coexist in nature, and this work potentially links the two channels to the observed subtypes in the observational diversity zoo of SNe Ia. 

The HV--NV1 sequence is preferentially found in star-forming environments; the inner regions of spiral galaxies (but not the bulge), which is consistent with relatively young progenitors and shorter delay times, as is expected in the single-degenerate channel. Although the HV and NV1 subtypes show a measurable difference in their light-curve properties, the sequence as a whole occupies a substantially narrower photometric range than the 1991T--NV2--1991bg sequence, lacking counterparts to faint (1991bg-like) or luminous (1991T-like) SNe Ia; this may indicate that the progenitor WDs have relatively uniform properties, e.g., explosions of WDs close to the Chandrasekhar mass ($M_{\rm Ch}$). Within such a relatively uniform progenitor framework, the pronounced spectroscopic difference between the HV and NV1 subtypes may instead arise from diversity in the explosion geometry. Asymmetric explosions of a near-$M_{\rm Ch}$ WD in the single-degenerate scenario can theoretically produce substantial diversity in the observed ejecta velocities through viewing-angle effects \citep{Maeda2010Nature}. More recent observations further indicate that asymmetric explosions in normal SNe Ia may result from mildly off-center ignition in a near-$M_{\rm Ch}$ WD \citep{Kwok2026ApJ}. The HV and NV1 subtypes may therefore represent distinct observational manifestations of a common near-$M_{\rm Ch}$ progenitor and explosion channel.

By contrast, the 1991T--NV2--1991bg sequence is broadly distributed across host morphologies and galactic locations, pointing to a wide delay-time distribution (favoring on average the older populations) expected in the double-degenerate channel \citep{Mannucci2006MNRAS, Maoz2014ARAA}. In addition, their luminosity diversity along the Phillips relation may be an outcome of a broad range of exploding WD masses, e.g., explosions of sub-Chandrasekhar WDs \citep{Sim_2010_ApJ_714L_52S}. We note that there are various, frequently mutually contradicting, constraints on the origin of the progenitor systems and the nature of the explosions of SNe Ia \citep{Maeda2016IJMPD}. The unified scenario suggested here needs to be further tested through different approaches; for example, a recent study of SNR 0509-67.5 in the Large Magellanic Cloud, the remnant of a 1991T-like SN Ia, indicates the sub-Chandrasekhar-mass WD explosion \citep{Das2025NatAs}, which is consistent with the proposed scenario in the present work. 

The present finding also provides a possible reconciliation of the apparent tension concerning the origin and nature of HV SNe. The observational properties of the SNe themselves have motivated a unified interpretation of the classical HV and NV classes, whereas their environmental properties have suggested different physical origins. Our results suggest that this tension may arise because the conventional NV class contains two distinct components, with NV1 representing a possible lower-velocity counterpart of the HV subtype within a broadly shared progenitor and explosion channel. Our finding also has an important implication for refining the future use of SNe Ia as cosmological distance indicators. For example, previous studies have argued that the conventional HV and NV classes follow different luminosity calibration relations \citep{Wang2009ApJL,Foley2011ApJ,Maeda2011MNRAS}. If the conventional NV class indeed contains an HV-related component represented by NV1 SNe, and if NV1 and NV2 SNe follow different luminosity--$\Delta m_{15}$ relations, the two subtypes may require separate calibration rules. Identifying these populations may help refine the luminosity calibration of SNe Ia. Our findings thus provide a new framework for understanding the origin of SN Ia diversity and may contribute to refining future SN Ia cosmology, highlighting the power of unsupervised ML in astrophysical data analysis.

\begin{acknowledgments}
The authors thank David Branch for reviewing the pre-submission manuscript and providing a number of constructive suggestions. The authors are also grateful to Ryoma Ouchi and Masaomi Tanaka for stimulating discussion. K.U. acknowledges financial support from Grant-in-Aid for the Japan Society for the Promotion of Science (JSPS) Fellows (22J22705 and 22KJ1986), and JSPS Overseas Fellowship. K.M. acknowledges support from JSPS KAKENHI grant Nos. JP18H05223, JP20H00174, JP20H04737, JP24KK0070, JP24H01810, JP23H04894, and JP26K22330. We thank the CfA Supernova Data Archive, the Berkeley Supernova Database, and WISeREP for access to supernova data.

All the spectral data are available from WISeREP\footnote{\url{https://www.wiserep.org}} \citep{Yaron_2012_PASP_124_668Y}. The light curve data are available from the CfA Supernova Data Archive. The host galaxy data are available from HyperLeda \citep{Makarov_2014_AA_570A_13M}. The code used for the spectral preprocessing, UMAP reduction, HDBSCAN clustering, statistical analyses, and visualization in this study is publicly available at GitHub (\url{https://github.com/KohkiUno/Ia_classification}).
\end{acknowledgments}

\software{
          UMAP \citep{McInnes2018UMAP},
          HDBSCAN \citep{Ester1996density,Campello2013density,Malzer2020hybrid},
          scikit-learn \citep{scikitlearn},
          astropy \citep{astropy:2013, astropy:2018, astropy:2022},
          NumPy \citep{Numpy},
          Matplotlib \citep{Matplotlib},
          Pandas \citep{Pandas},
          Scipy \citep{Scipy}
          }

\appendix

\section{Data Selection and Preprocessing}  \label{app:data_and_preprocessing}

\subsection{Data Selection} \label{app:data_selection}
Our sample is constructed from reduced SN Ia spectra available in the Center for Astrophysics (CfA) Supernova Data Archive\footnote{\url{https://lweb.cfa.harvard.edu/supernova/SNarchive.html}} \citep{Jha2006AJ_131_527J, Matheson_2008_AJ_135_1598M, Blondin_2012_AJ_143_126B} and the Berkeley Supernova Database\footnote{\url{http://heracles.astro.berkeley.edu/sndb/info}} \citep{Silverman_2012_MNRAS_425_1789S, Stahl_2020_MNRAS_492_4325S}. To construct a uniformly defined sample suitable for the present spectral analysis, we restrict the sample to spectra within $-2.5~{\rm day} < t < +2.5~{\rm day}$. When multiple spectra are available within $-2.5~{\rm day} < t < +2.5~{\rm day}$, we select the spectrum obtained closest to their maximum light. We further checked the phase distributions of the NV1, NV2, and HV subtypes within the adopted interval. For all three subtypes, the distributions peak near maximum light and have broadly similar shapes, and we therefore find no indication that any particular subtype is preferentially composed of systematically earlier- or later-phase spectra. This supports that the cluster separation is not driven by a phase bias among the populations.

We additionally require that (1) the spectrum covers the wavelength range of $5000$--$7000$~{\AA}, (2) the host galaxy is securely identified, and (3) the SN Ia subtype has been previously classified \citep{Wang2009ApJL,Wang2013Sci}. These criteria reduce variations caused by spectral evolution and incomplete wavelength coverage, and allow the selected spectra to be analyzed in a homogeneous manner. The spectra were reduced and flux-calibrated following the procedures described in the original data-release papers \citep{Jha2006AJ_131_527J, Matheson_2008_AJ_135_1598M, Blondin_2012_AJ_143_126B, Silverman_2012_MNRAS_425_1789S, Stahl_2020_MNRAS_492_4325S}, including photometry-spectroscopy B-V color check \citep{Matheson_2008_AJ_135_1598M}, template subtraction, and color-matching correction \citep{Silverman_2012_MNRAS_425_1789S}. These studies showed that host-galaxy contamination is not significant near maximum light. We further apply continuum normalization before the ML analysis (see below), which removes the large-scale flux component and minimizes sensitivity to the flux-calibration and reddening uncertainties. Our final sample consists of 119 SNe, including 75 SNe in the NV class, 21 SNe in the HV class, 9 SNe in the 1991T-like class, 8 SNe in the 1991bg-like class, and 6 peculiar SNe Ia, comprising 5 SNe Iax and 1 SN 2000cx-like event. Table~\ref{tab:ex1} summarizes the basic parameters of the SNe Ia in our sample.

Note that the selected sample is not intended to constitute a statistically complete or volume-limited sample of the underlying SN Ia population. The samples were assembled through several observing programs and may therefore be affected by survey-dependent selection effects. Accordingly, the relative numbers of objects in the individual classes should not be interpreted as their intrinsic population fractions. However, the purpose of this study is to compare the spectral, photometric, and environmental properties of the identified populations within the adopted sample. In particular, the photometric and environmental quantities examined in this study are not used to define the populations in the clustering analysis, and therefore provide independent post-hoc tests of the identified populations. Thus, although possible sample incompleteness prevents us from interpreting the relative numbers of objects in each population, informative statistical comparisons among the identified populations can still be made within the adopted sample.

\subsection{Data Preprocessing} \label{app:data_preprocessing}
\begin{figure}[htbp]
\plotone{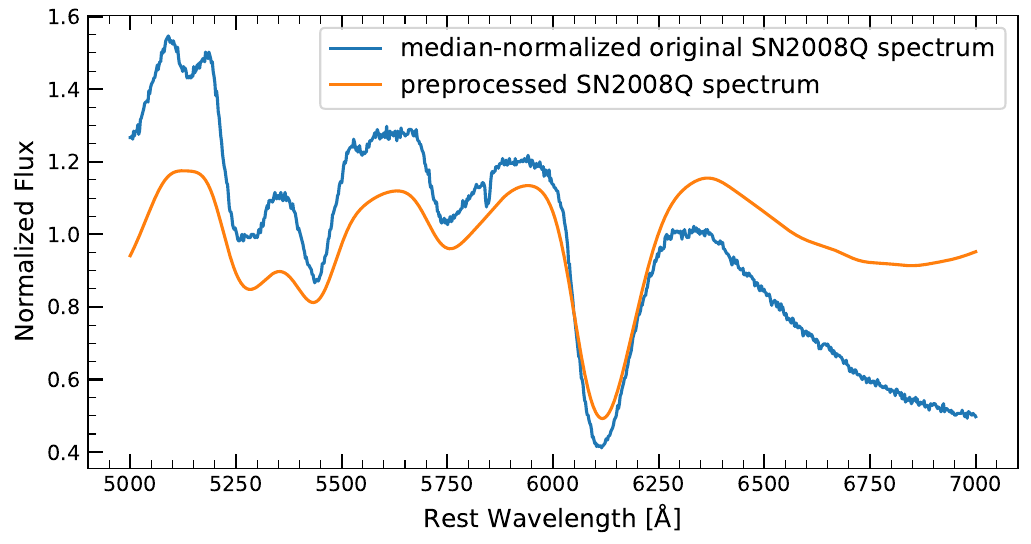}
\caption{
An example of comparison between original and preprocessed spectra.
The blue spectrum shows the original spectrum of SN 2008Q. Note that the spectrum is normalized by the median flux to align the scale. The orange spectrum is the preprocessed spectrum obtained using median normalization, LOWESS continuum normalization, and Gaussian smoothing with the 30-{\AA} kernel.
}
\label{fig:ex1}
\end{figure}

First, we correct their redshifts. We then extract the wavelength range of $5100$--$6450$ {\AA} in the rest frame. Next, we normalize the spectra in order to extract the line components, applying median normalization followed by continuum normalization. In the median normalization, each spectrum is divided by the median flux within the extracted wavelength range, which removes the arbitrary overall flux scale and places all spectra on a common amplitude. In the continuum normalization, we then divide the median-normalized spectrum by a quasi-continuum, which is generated from the LOWESS smoothing \citep{Cleveland1979robust,Cleveland1988locally} with a parameter of $\texttt{frac}=0.3$ for the same spectrum. This step removes the broad, large-scale continuum shape, including residual effects of flux calibration and reddening. Finally, we smooth the normalized spectra with a Gaussian kernel. To smooth out the differences in the wavelength resolutions of the instruments with which the spectra were taken, we adopt a sufficiently large kernel size, i.e., $30$ {\AA} (see Figure~\ref{fig:ex1}). We note that the LOWESS and Gaussian smoothing play different roles: the preprocess using LOWESS defines and removes the continuum, whereas the Gaussian smoothing is a binning of the spectra. We tested the effects of the kernel size between $20$--$40$ {\AA} and the wavelength range varying the boundaries by $\pm 50$ {\AA} on our results of the dimension reduction, and found that the results are not affected by them.

%%%%%%%%%%%%%%%%%%%%%%%%%%%%%%%%%%%%%%%%%%%%%%%%%%%%%%%%%%%%%%%%%%%%%%%%%%%%%%%
%%%%%%%%%%%%%%%%%%%%%%%%%%%%%%%%%%%%%%%%%%%%%%%%%%%%%%%%%%%%%%%%%%%%%%%%%%%%%%%

\section{Unsupervised Machine Learning} \label{app:ML}

\subsection{UMAP} \label{app:UMAP}

UMAP \citep{McInnes2018UMAP} is a manifold learning technique for nonlinear dimension reduction. UMAP is largely based on manifold theory and topological data analysis. The concepts of UMAP are as follows: (1) the input data are uniformly distributed on the manifold, (2) the manifold is locally connected, and (3) UMAP reduces the manifold dimension while preserving the topological structure.

We use the UMAP module\footnote{\url{https://umap-learn.readthedocs.io/en/latest/index.html}} in Python. In practice, UMAP is mainly characterized by five hyperparameters: \texttt{n\_neighbors}, \texttt{min\_dist}, \texttt{n\_components}, \texttt{random\_state}, and \texttt{metric}. The value of \texttt{n\_neighbors} controls the structure size when UMAP learns the manifold structure of the data, i.e., a low value focuses on the small local structure, while a high value focuses on the global structure. The value of \texttt{min\_dist} represents the grouping size of the data points; a small/large value leads to identification of more/less densely-distributed points as group members. Therefore, a small value usually works the best in terms of the clustering. The value of \texttt{n\_components} is the dimension of the projection. The value of \texttt{random\_state} is the random seed parameter. The parameter of \texttt{metric} controls how distance is computed. We set the four parameters as follows: $\texttt{min\_dist} = 0.0$, $\texttt{n\_components} = 2$, $\texttt{random\_state} = 50$, and $\texttt{metric} = \texttt{`euclidean'}$. We adopt $\texttt{n\_components}=2$ as the lowest-dimensional embedding. Increasing the embedding dimension may preserve additional local structure and reveal smaller-scale features. However, it may also produce less clearly defined substructures and thereby complicate their physical interpretation. We therefore retained the two-dimensional embedding as the simplest representation that clearly distinguishes the main populations. To further assess the robustness of the UMAP dimension reduction, including possible projection effects associated with the two-dimensional embedding, we compare the UMAP representation with an independent three-dimensional PCA analysis (see below).

\begin{figure}[htbp]
\plotone{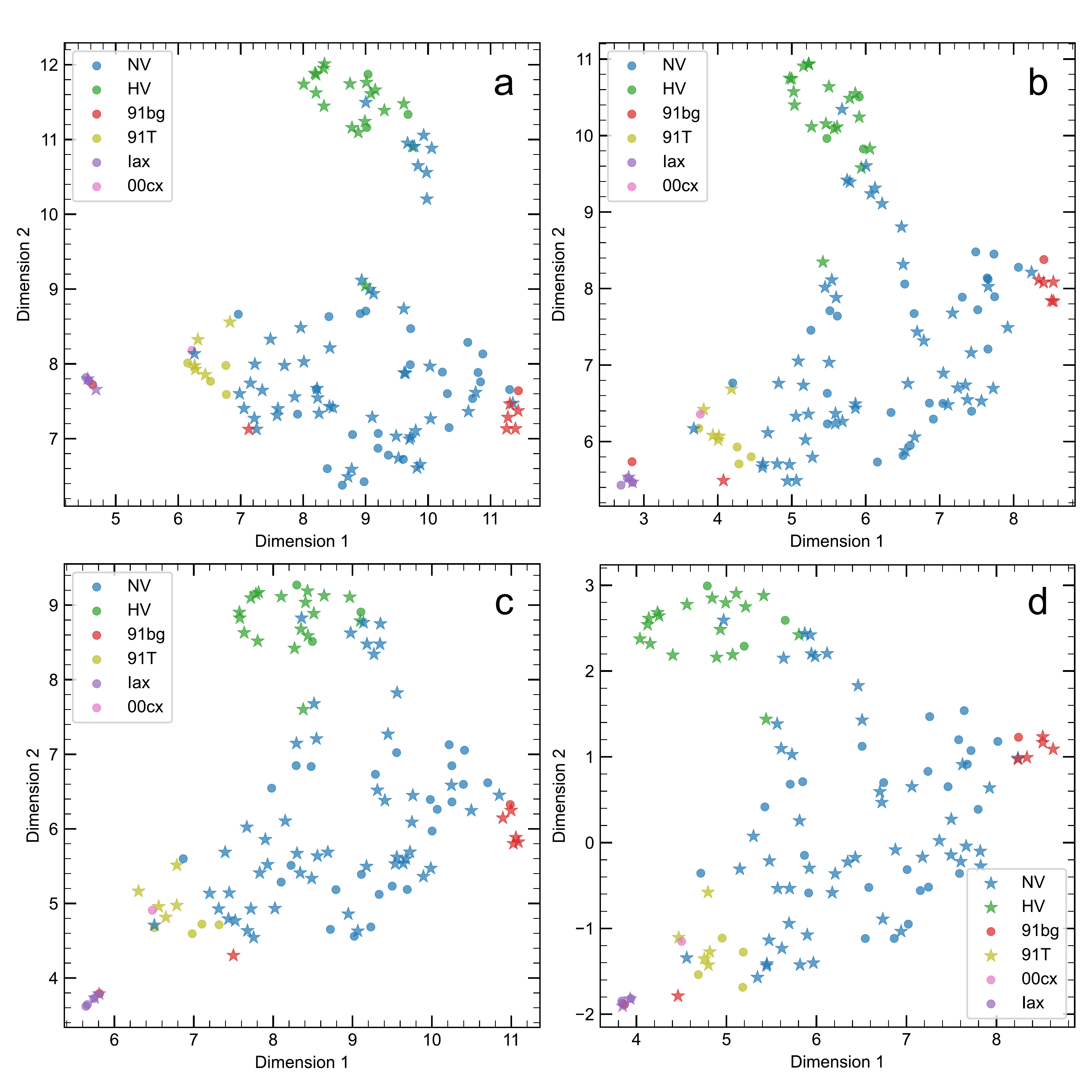}
\caption{
Two-dimensional plots for the UMAP results, based on different choices of the hyperparameter.
The same as Figure~\ref{fig:1}a but with different values adopted for the hyperparameter, $\texttt{n\_neighbors}$. The panels (a), (b), (c), and (d) show the results of the UMAP dimension reduction adopting $\texttt{n\_neighbors} = 12, 16, 20$, and $24$, respectively.
}
\label{fig:ex2}
\end{figure}

The ML results can depend on the hyperparameters. In particular, UMAP is mainly controlled by \texttt{n\_neighbors}. To test the robustness of the UMAP results, we perform a series of the same analysis with different values for \texttt{n\_neighbors}: $\texttt{n\_neighbors} = 12, 16, 20, 24$. The results are shown in Figure~\ref{fig:ex2}. Figure~\ref{fig:ex2} shows that the SNe with the same (original) label(s) are always mapped in close proximity, irrespective of the value of the hyperparameter. This exercise demonstrates that UMAP captures the spectral features of each subtype, and supports the robustness of the UMAP results.

It has been noted that nonlinear embedding methods such as UMAP can sometimes introduce artificial discontinuities (`false tears'), producing apparent substructure that is finer than that genuinely present in the data. We therefore do not rely on the UMAP embedding alone to establish the reality of the identified substructure. In addition to the hyperparameter and random-seed tests, we cross-check the UMAP structure against the linear PCA representation (see below). Furthermore, and most importantly, the identified subtypes are also separated in observables that were not used as input to the UMAP analysis; because these external properties cannot be affected by any false-tear behavior of the embedding, their consistency with the cluster assignment indicates that the division is not an artifact of the dimension reduction.

%%%%%%%%%%%%%%%%%%%%%%%%%%%%%%%%%%%%%%%%%%%%%%%%%%%%%%%%%%%%%%%%%%%%%%%%%%%%%%%
%%%%%%%%%%%%%%%%%%%%%%%%%%%%%%%%%%%%%%%%%%%%%%%%%%%%%%%%%%%%%%%%%%%%%%%%%%%%%%%

\subsubsection{UMAP with PCA} \label{app:UMAP_with_PCA}
\begin{figure*}[htbp]
\plotone{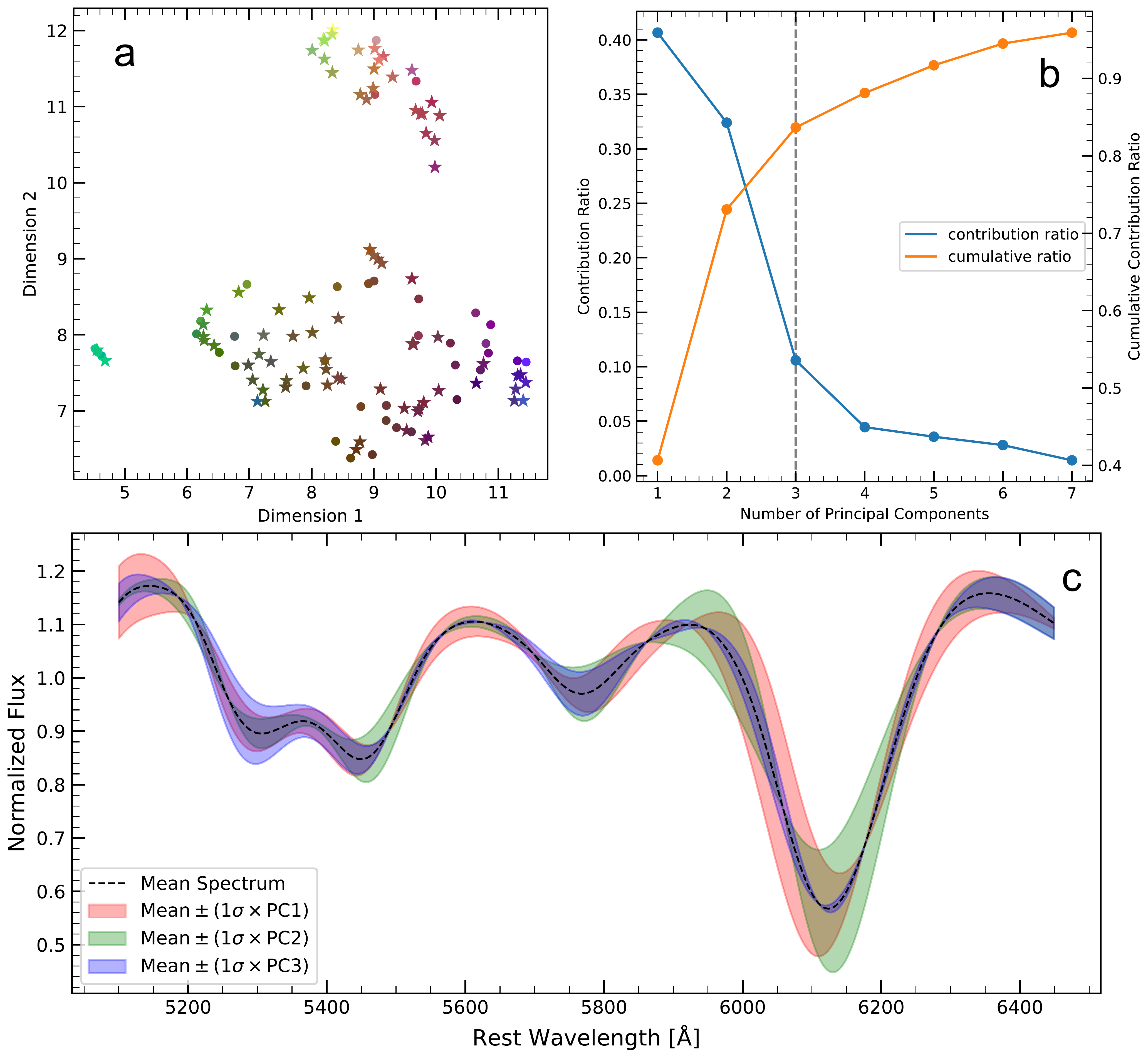}
\caption{
UMAP plot combined with PCA. 
Panel (a): A two-dimensional UMAP embedding with $\texttt{n\_neighbors}=12$, with the RGB color scale mapped by the normalized PCA coefficients of the first three PCA components. The red, green, and blue correspond to the first, second, and third PCA components, respectively. The plot shows a smooth color transition from green to blue along Dim1, with red as the base color, indicating that UMAP is roughly consistent with the PCA results and supporting that the UMAP embedding works well.
Panel (b): The contribution ratio of the $n$-th principal component (blue) and the cumulative contribution ratio (orange). The cumulative ratio up to the third component accounts for $\sim 80\%$ of the variance of the original dataset, justifying the correlation test between UMAP and PCA up to the third component.
Panel (c): Reconstructed spectra obtained by adding the mean spectrum to each of the first three components, scaled with the $\pm1\sigma$ range of the corresponding PCA coefficients. The components illustrate how spectral features vary along each principal axis. The first component traces a typical spectrum of normal SNe Ia, accounting for $\sim 40\%$ of the variance. The second and third components are mainly associated with temperature variations, tracing the depth of \ion{Si}{2} and \ion{S}{2} lines, respectively. 
}
\label{fig:ex3}
\end{figure*}

To test the robustness of UMAP dimension reduction, we combine UMAP with another dimension reduction analysis; PCA, using the scikit-learn module\footnote{\url{https://scikit-learn.org/stable/modules/generated/sklearn.decomposition.PCA.html}} (Figure~\ref{fig:ex3}). PCA is a classical and well-known statistical technique using linear transformation. PCA identifies the principal components, which form an orthonormal basis ordered in descending order of explained variance, and projects the original input data onto the vector space spanned by these basis vectors. Although the efficiency of compressing information by PCA is inferior to that by UMAP due to its limitation to linear transformation, PCA helps us to interpret the nonlinear UMAP results.

We compress the original 675-dimensional data into 3-dimensional space by PCA, and use the three PCA components for color-coding the UMAP plot (Figure~\ref{fig:ex3}a). We normalize the PCA coefficients up to the third component and map them to the RGB color scale; red, green, and blue correspond to the first, second, and third components, respectively. Figure~\ref{fig:ex3}a shows a smooth color transition from green to blue along Dim1, with red as the base color. Accordingly, the 1991T-like side (left side of Dim1) is dominated by the second component, whereas the 1991bg-like side (right side) is dominated by the third component. This indicates that UMAP captures data structures consistent with the first three PCA components. The cumulative contribution ratio (Figure~\ref{fig:ex3}b) also demonstrates that the first three PCA components account for $\sim 80\%$ of the original variance, with higher-order components contributing less significantly ($\lesssim 5\%$). Thus, the correlation between UMAP and PCA up to the third component provides additional support for the robustness of UMAP. Furthermore, although PCA captures the major structure of the data, there are regions where the colors appear mixed (especially for the NV region), indicating the limitation of the linear PCA, while nonlinear UMAP can better resolve the complex features that PCA may overlook. These consistencies and discrepancies highlight the capability of UMAP for extracting complex structures.

Figure~\ref{fig:ex3}c shows the reconstructed spectrum based on the first three principal components. The spectral features of the first (red) component represent those of normal SNe Ia, exhibiting \ion{S}{2} and \ion{Si}{2} absorption lines covering medium to high velocities. This component shows the fundamental spectral shape underlying all SNe Ia types and accounts for $\sim 40\%$ of the variance in the original spectra (Figure~\ref{fig:ex3}b). The second and third components are mainly associated with temperature variations in SNe Ia. The second component (green) traces the depth of the \ion{Si}{2} lines, ranging from deep to shallow absorption, while the third component (blue) is more sensitive to the depth of the \ion{S}{2} lines. The two components can explain additional $\sim 33\%$ and $\sim 10\%$ of the variance, respectively. The 1991T-like SNe Ia, which are characterized by higher temperatures, are associated with the green component, while the 1991bg-like SNe Ia, which are cooler, are associated with the blue component. Furthermore, the 1991T--normal--1991bg sequence shows a smooth color transition from green to blue along Dim1, which indicates that PCA can roughly capture key features of SNe Ia. On the other hand, the HV subtype is mainly dominated by the red component, but a subset is dominated by the green component. This suggests the limitation of PCA; it is difficult to isolate the HV subtype by a single component. At the same time, this highlights the advantage of UMAP, which can more clearly extract key features of SNe Ia.

Combining the PCA results and pre-labeled populations, we can roughly interpret the dimensions derived from the nonlinear UMAP reduction: Dim1 corresponds to temperature, and Dim2 corresponds to Si velocities. These results imply that the global structure extracted by UMAP is similar to that obtained by PCA, but UMAP retains local features through nonlinear transformation, emphasizing its power as a tool for investigating complex structures. Furthermore, the correlation between UMAP and PCA supports the robustness of the UMAP results and the selection of the hyperparameters.

%%%%%%%%%%%%%%%%%%%%%%%%%%%%%%%%%%%%%%%%%%%%%%%%%%%%%%%%%%%%%%%%%%%%%%%%%%%%%%%
%%%%%%%%%%%%%%%%%%%%%%%%%%%%%%%%%%%%%%%%%%%%%%%%%%%%%%%%%%%%%%%%%%%%%%%%%%%%%%%

\subsection{HDBSCAN} \label{app:HDBSCAN}
Density-Based Spatial Clustering of Applications with Noise\footnote{\url{https://scikit-learn.org/stable/modules/generated/sklearn.cluster.DBSCAN.html}} \citep[DBSCAN;][]{Ester1996density} is a density-based clustering algorithm. DBSCAN first finds some core members in high-density regions, and then the clusters continue to expand as long as a distance between two data points is below the maximum distance, which is determined by a hyperparameter, \texttt{eps} . The parameter \texttt{eps} is the maximum distance to merge two neighboring points into one cluster. The advantage of DBSCAN is that we do not need to provide the prior number of clusters (unlike the k-means clustering). On the other hand, the disadvantage is that it is difficult to identify clusters simultaneously covering a range of different densities in the clustered members, since DBSCAN determines the neighbors based on a single distance parameter. Namely, to identify clusters in which the sample points are densely packed, we need to set a small value for \texttt{eps}, but then the algorithm misses clusters that consist of sparsely distributed data points. 

Hierarchical DBSCAN \footnote{\url{https://hdbscan.readthedocs.io/en/latest/index.html}} \citep[HDBSCAN;][]{Campello2013density} is an improved algorithm of DBSCAN. HDBSCAN first computes the mutual reachability distance among data points, and then builds a minimum spanning tree with Prim's algorithm \citep{Prim1957shortest}. Based on the spanning tree, HDBSCAN constructs a cluster hierarchy, and condenses the cluster hierarchy based on a parameter that defines the minimum cluster size,  \texttt{min\_cluster\_size} (hereafter \texttt{mcs}), which is a unique hyperparameter used in HDBSCAN. Specifically, the parameter \texttt{mcs} is set as the minimum number of points to be considered as one cluster. Finally, HDBSCAN extracts the stable clusters from the condensed tree by automatically varying a distance parameter that corresponds to \texttt{eps} in DBSCAN. Unlike DBSCAN, HDBSCAN can simultaneously identify clusters with different densities, since HDBSCAN sets different density thresholds for each cluster. However, a drawback of this approach encountered by HDBSCAN is that it sometimes returns a number of micro-clusters depending on the hyperparameter; to identify small clusters, the algorithm requires a small value of \texttt{mcs}, but then it becomes difficult to capture large-scale clusters.

We employ a hybrid algorithm of DBSCAN and HDBSCAN \citep[][in the main text, we refer to this algorithm as HDBSCAN]{Malzer2020hybrid}. This clustering algorithm has two hyperparameters, \texttt{mcs} and \texttt{cluster\_selection\_epsilon} (hereafter \texttt{cse}). The parameter \texttt{mcs} is the same as used in HDBSCAN, while \texttt{cse} is similar to \texttt{eps} in DBSCAN. In this algorithm, the micro-clusters generated by HDBSCAN are replaced by the result of DBSCAN. Namely, large-scale samples, which are separated into micro-clusters by HDBSCAN, are clustered by DBSCAN with \texttt{cse}; small-scale samples, which are not affected by micro-scale clustering of HDBSCAN, are clustered by HDBSCAN \citep[for details, see][]{Malzer2020hybrid}. To guarantee the robustness of the clustering analysis, we set \texttt{mcs} as the minimum value of 2. \texttt{cse} is set sufficiently large so that it can separate the known subtypes, e.g., NV and HV. 

\begin{figure}[htbp]
\plotone{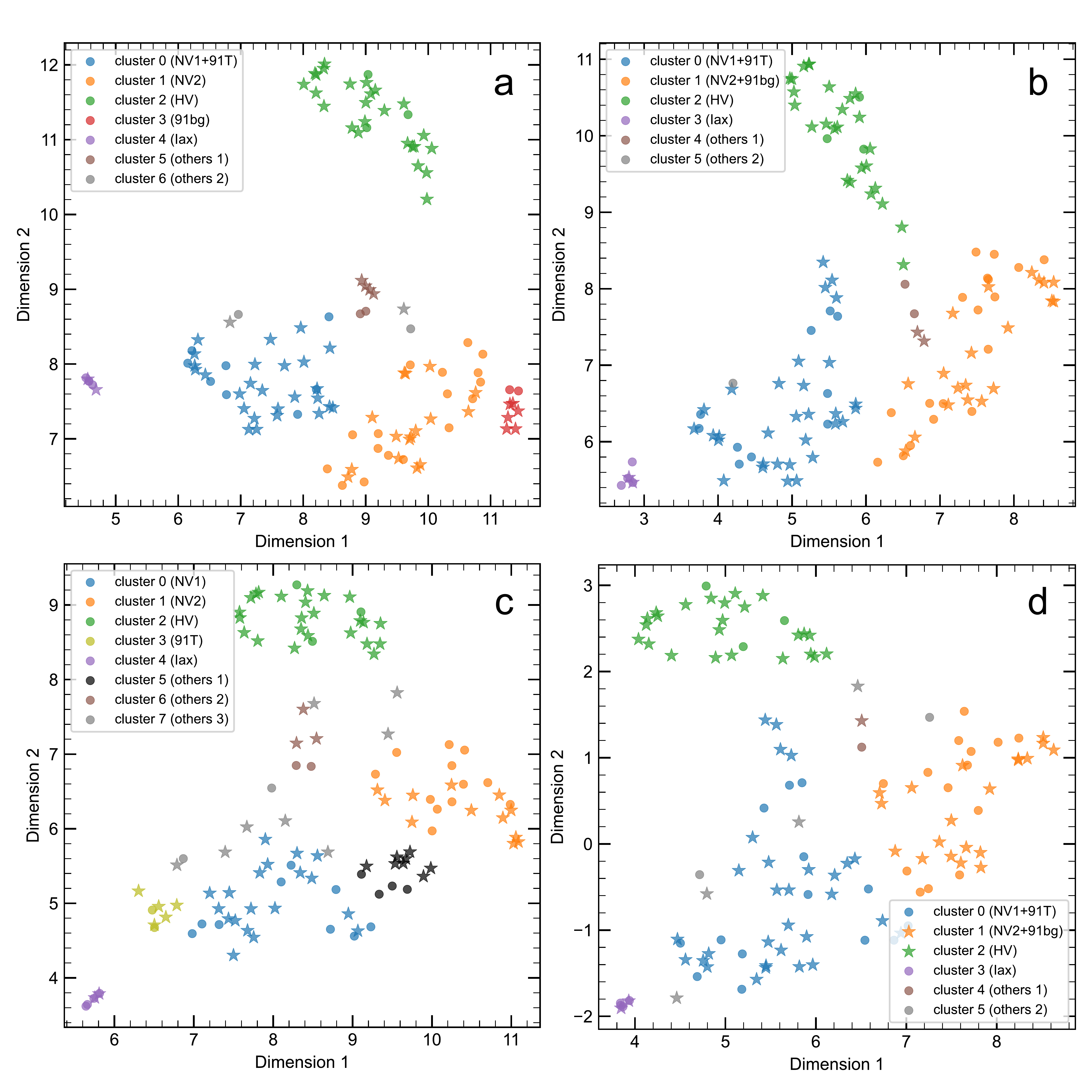}
\caption{
Clustering results using HDBSCAN as applied to the UMAP results with different values for the hyperparameter, $\texttt{n\_neighbors}$.
The same as Figure~\ref{fig:1}b, but for different values of $\texttt{n\_neighbors}$ adopted in the UMAP (as shown in Figure~\ref{fig:ex2}; $\texttt{n\_neighbors} = 12, 16, 20$, and $24$, respectively, in panels (a), (b), (c), and (d)). In panels (a), (b), (c), and (d), we set the clustering hyperparameter, \texttt{cse}, as $0.475$, $0.450$, $0.380$, and $0.410$, respectively.
}
\label{fig:ex4}
\end{figure}

In Figure~\ref{fig:ex4}, we plot the results of the clustering algorithm applied to the UMAP results obtained with different choices of the hyperparameters (Figure~\ref{fig:ex2}). Figure~\ref{fig:ex4} shows that the HV and peculiar subtypes can be clearly identified as individual clusters, irrespective of the choice of the hyperparameters -- these clusters are very stable and their classifications are robust. On the other hand, 1991T-like and 1991bg-like subtypes are unstable; these subtypes sometimes merge with the NV population, and the ML algorithm adopted in the present work does not always identify them as isolated clusters. Most importantly, we find that the NV class is always divided into at least two subtypes in all the trials with the different choices of the hyperparameters, supporting that the sub-level classification of the NV type is not an artifact, but it reflects the previously-overlooked sub-populations behind the NV class. We further emphasize that we also confirm the robustness of the new NV1 and NV2 subtypes from several different perspectives (see Figures~\ref{fig:1}c, \ref{fig:2}, and \ref{fig:4}), and the K--S test (see Table~\ref{tab:ex2}), on top of the hyperparameter test.

%%%%%%%%%%%%%%%%%%%%%%%%%%%%%%%%%%%%%%%%%%%%%%%%%%%%%%%%%%%%%%%%%%%%%%%%%%%%%%%
%%%%%%%%%%%%%%%%%%%%%%%%%%%%%%%%%%%%%%%%%%%%%%%%%%%%%%%%%%%%%%%%%%%%%%%%%%%%%%%

\section{Characterization of the Identified Clusters} \label{app:cluster_characterization}

\subsection{Locations of the SNe within Their Host Galaxies} \label{app:Rsn_Rgal}
We estimate the SN relative separation from the host core as normalized by the host radius ($R_{\rm sn}/R_{\rm gal}$) for each SN, following the procedure presented by \citet{Wang2013Sci}. The physical parameters of the host galaxies are gathered from the HyperLeda\footnote{\url{http://atlas.obs-hp.fr/hyperleda/}} \citep{Makarov_2014_AA_570A_13M} and the NASA/IPAC Extragalactic Database\footnote{\url{https://ned.ipac.caltech.edu/}} (NED). We assume that every galaxy is represented by a circular disk, and that the apparent axis ratio of the galaxy is determined only by the inclination. For a galaxy with projected semi-major and semi-minor axes $a$ and $b$, respectively, we define $\phi = {\rm PA}_{\rm sn}-{\rm PA}_{\rm gal}$, where ${\rm PA}_{\rm sn}$ is the position angle of the SN relative to the host-galaxy center and ${\rm PA}_{\rm gal}$ is the position angle of the galaxy major axis. The projected galaxy radius along the SN direction is then given by
\begin{equation}
R_{\rm gal}(\phi)=\frac{ab}{\sqrt{a^{2}\sin^{2}\phi+b^{2}\cos^{2}\phi}}.
\end{equation}
We then define the normalized offset as $R_{\rm sn}/R_{\rm gal}(\phi)$, where $R_{\rm sn}$ is the physical separation between the SN and the host center. Also, in the main text, we use ${R_{\rm sn}}/{R_{\rm gal}(\phi)}$ as ${R_{\rm sn}}/{R_{\rm gal}}$. HyperLeda and NED provide us with the apparent diameter, the axis ratio, and the position angle of the galaxy. We calculate the separation angle and the position angle of the SN. The uncertainty in this measurement is dominated by the uncertainty in the apparent diameter, which is taken into account as an error.

A potential concern is the robustness of host galaxy identification, especially for events with $R_{\rm sn}/R_{\rm gal} > 1$. In our sample, however, this effect is negligible because the SNe are confined to the local universe ($z \lesssim 0.05$), where hosts can be securely identified even at separations of $R_{\rm sn}/R_{\rm gal} \sim 2$. Another possible concern is that our calculation of $R_{\rm sn}/R_{\rm gal}$ may introduce a systematic error between elliptical and spiral galaxies. This possible systematic error is unlikely to be important for our statistical conclusions, since elliptical galaxies account for only $\lesssim 10\%$ of our sample (Figure~\ref{fig:3}).

\subsection{Host Galaxy Types} \label{app:host_galaxy}
We plot the distribution of the host galaxy types based on the de Vaucouleurs classification in Figure~\ref{fig:3}. The morphological type codes are obtained from HyperLeda, and we map the values to the corresponding galaxy types. These codes are listed in Table~\ref{tab:ex1}. For the two objects without data in Table~\ref{tab:ex1}, their morphological type codes are not available in HyperLeda. These objects were excluded from the plot, but this exclusion does not impact our statistical analysis, as the sample size is sufficiently large.

\subsection{Spectral Line Properties} \label{app:R_si}
The properties of the silicon absorption lines (EWs of \ion{Si}{2} $\lambda$5972 and \ion{Si}{2} $\lambda$6355, $v_{\rm Si}$, and $\mathcal{R} ({\rm Si~II})$) are extracted from each of the original spectra. First, we determine the approximate positions in the characteristic wavelengths that define the profiles of \ion{Si}{2} $\lambda$5972 and \ion{Si}{2} $\lambda$6355 as follows. We define the blue and red bounds in the wavelengths covering the two absorption lines. We then determine the absorption minimum of \ion{Si}{2} $\lambda$6355 ($\lambda_{\rm min,6355}$) as the wavelength at which the flux reaches the minimum value in $5750$--$6250$ {\AA}. The blue and red bounds of \ion{Si}{2} $\lambda 6355$ are determined by the wavelengths at which the flux reaches the maximum value in the wavelength ranges of $5800- \lambda_{\rm min,6355}$ {\AA} (blue bound) and $\lambda_{\rm min,6355} - 6400$ {\AA} (red bound). The blue bound of \ion{Si}{2} $\lambda 6355$ thus determined is further taken as the red bound of \ion{Si}{2} $\lambda 5972$. The blue bound of \ion{Si}{2} $\lambda 5972$ is set as the wavelength at which the flux reaches the maximum value in the range of $5500$--$5750$ {\AA}. With these procedures, we approximately extract the characteristic wavelengths that define the profiles of \ion{Si}{2} $\lambda$5972 and \ion{Si}{2} $\lambda$6355. Next, we remove bad pixels and narrow \ion{Na}{1}~D lines from the background, by applying the 3-sigma clipping method. The standard deviation is estimated from the Gaussian process regression, which is converted into the final error in the EW measurement. 

Then, we improve/refine the characteristic wavelength ranges for the spectral lines under consideration. We smooth the original spectrum with the linear weighted moving average method, and re-measure the `true' blue and red bounds of the absorption lines as well as $\lambda_{\rm min, 6355}$, by applying the same approach as described above to the clipped spectrum. In addition, we define the absorption minimum of \ion{Si}{2} $\lambda$5972 ($\lambda_{\rm min,5972}$) as the wavelength at which the flux reaches the minimum value between the blue and red bounds of \ion{Si}{2} $\lambda$5972. Finally, a continuum is set as a straight line connecting the true blue and red bounds of each absorption line, and then the EW is computed by simply integrating the spectrum over the wavelength window for each line. In addition, $v_{\rm Si}$ is obtained from $\lambda_{\rm min, 6355}$, and $\mathcal{R} ({\rm Si~II})$ is defined as the ratio of the absorption depth at $\lambda_{\rm min, 5972}$ to that at $\lambda_{\rm min, 6355}$.

\subsection{Mean Spectra of Main Populations} \label{app:mean_spec}
\begin{figure*}[htbp]
\plotone{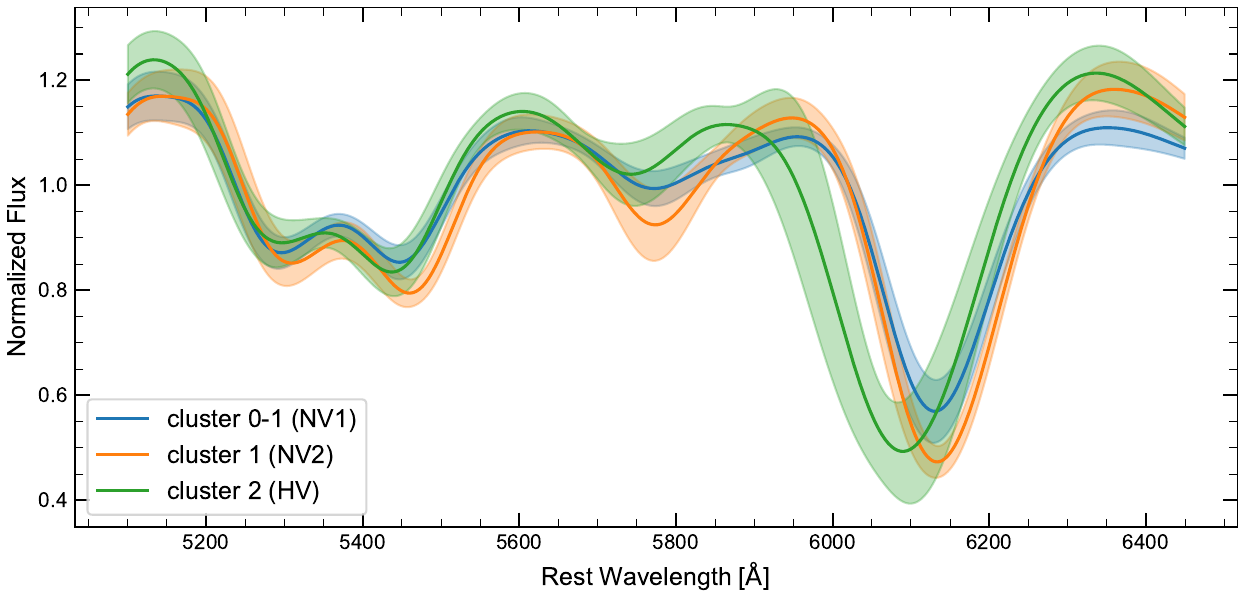}
\caption{
Mean spectra of the main populations, shown with the $1\sigma$ range within each population. The same as Figure~\ref{fig:1}c, but for NV1 (blue), NV2 (orange), and HV (green) populations shaded with the associated $1\sigma$ regions.
}
\label{fig:ex5}
\end{figure*}

We already show the mean spectra for all clusters in Figure~\ref{fig:1}c. To further support the discussion in the main text, we also present the mean spectra of the main populations (NV1, NV2, and HV) with $1\sigma$ shaded regions in Figure~\ref{fig:ex5}, to visually illustrate the statistical robustness of the spectral differences among these clusters. Even taking into account the $1\sigma$ range, it is seen that the NV1 population exhibits relatively shallower \ion{Si}{2} lines and faster \ion{S}{2} lines than those of NV2. HV clearly shows fast \ion{Si}{2} lines, which is consistent with the classical classification scheme. These results strengthen the conclusions from Figure~\ref{fig:1}c: NV1 is spectroscopically distinct from NV2 despite their similar Si velocities, and HV maintains its characteristic high velocity features. The supplementary figure thus confirms that the subtype differences emphasized in the main text are not artifacts of averaging, but remain clearly visible even when the spectral diversity within each population is taken into account.

%%%%%%%%%%%%%%%%%%%%%%%%%%%%%%%%%%%%%%%%%%%%%%%%%%%%%%%%%%%%%%%%%%%%%%%%%%%%%%%
%%%%%%%%%%%%%%%%%%%%%%%%%%%%%%%%%%%%%%%%%%%%%%%%%%%%%%%%%%%%%%%%%%%%%%%%%%%%%%%

\subsection{Statistical Tests} \label{app:statistics}
Objects assigned by HDBSCAN as noise points (i.e., not belonging to any cluster) are excluded from the statistical comparisons, which are therefore based only on the objects assigned to the NV1, NV2, and HV clusters. Because possible reassignments near the cluster boundaries would affect only a small fraction of each population, they do not change the statistical comparisons. We compared the distributions of $R_{\rm sn}/R_{\rm gal}$, $\Delta m_{15}$, and $\mathcal{R}({\rm Si~II})$ among the SN Ia subtypes using two-sample K--S tests. In addition to the $p$-values, we report the K--S statistic value of $D$ as a measure of effect size, where $D$ is the maximum absolute difference between the two empirical cumulative distributions. For each physical quantity, pairwise subtype comparisons were performed. To account for multiple comparisons, the resulting $p$-values are corrected within each set of the tests using the Holm correction, which accounts for the increased risk of false-positive results arising from multiple tests. In the statistical discussion, we use the Holm-adjusted $p$-value. The summary of the K--S test is shown in Table~\ref{tab:ex2}.

Furthermore, to assess whether the K--S results are sensitive to the measurement uncertainties of the normalized SN offset, we additionally performed a perturbation test. For each SN, the value of $R_{\rm sn}/R_{\rm gal}$ is redrawn from a Gaussian distribution centered on its measured value with a standard deviation equal to its quoted uncertainty, and the two-sample K--S tests with the Holm correction are repeated $10^{4}$ times. Even in the test, the Holm-adjusted p-values yield the same statistical conclusions within the $1\sigma$ range, indicating that the significance evaluated for $R_{\rm sn}/R_{\rm gal}$ is not affected by the measurement uncertainties.

\clearpage

\startlongtable
\begin{deluxetable*}{lccccccccccc}
\tabletypesize{\scriptsize}
\tablewidth{0pt}
\tablecaption{Parameters of the SN Ia sample \label{tab:ex1}}
\tablehead{
\colhead{SN} & \colhead{type\tablenotemark{a}} & \colhead{phase\tablenotemark{b}} &
\colhead{cluster\tablenotemark{c}} & \colhead{host galaxy} & \colhead{host type\tablenotemark{d}} &
\colhead{$R_{\rm sn}/R_{\rm gal}$} & \colhead{EW} & \colhead{EW} &
\colhead{$v_{\rm Si}$} & \colhead{$\Delta m_{15}$\tablenotemark{e}} & \colhead{$\mathcal{R} ({\rm Si~II})$} \\
\colhead{} & \colhead{} & \colhead{} & \colhead{} & \colhead{} & \colhead{} &
\colhead{} & \colhead{[\ion{Si}{2} 6355]} & \colhead{[\ion{Si}{2} 5972]} &
\colhead{[$10^4{\rm ~km~s^{-1}}$]} & \colhead{} & \colhead{}
}
\startdata
91bg	&	91bg	&	0	&	3	&	NGC4374	&	-4.4	&	0.28(001)$^{f}$	&	103.1(01)	&	47.7(02)	&	1.09(001)		&	--	&	0.63			\\
94D	    &	NV	&	0.35	&	1	&	NGC4526	&	-1.9	&	0.06(000)	&	99.7(02)	&	19.6(02)	&	1.06(000)		&	1.37	&	0.28			\\
94S	    &	NV	&	1	&	1	&	NGC4495	&	2.1	&	0.84(007)	&	78.8(02)	&	4.70(02)	&	1.02(001)		&	0.94	&	0.09			\\
96ai	&	NV	&	-0.1	&	0	&	NGC5005	&	4.0	&	0.18(001)	&	81.5(09)	&	17.3(10)	&	1.05(001)		&	0.88	&	0.18			\\
96C	    &	NV	&	1.98	&	0	&	PGC049153	&	4.4	&	0.55(009)	&	83.0(06)	&	10.5(05)	&	1.03(001)		&	0.93	&	0.19			\\
96X	    &	NV	&	0.31	&	5	&	NGC5061	&	-4.3	&	0.63(004)	&	94.7(02)	&	18.2(02)	&	1.15(001)		&	1.26	&	0.21			\\
97bp	&	HV	&	-0.23	&	2	&	NGC4680	&	0.3	&	0.60(005)	&	171.3(05)	&	9.70(02)	&	1.53(001)		&	1.08	&	0.09			\\
97dt	&	NV	&	0.21	&	0	&	NGC7448	&	5.0	&	0.43(003)	&	89.1(02)	&	13.5(02)	&	1.10(000)		&	1.04	&	0.17			\\
97Y	    &	NV	&	0	&	1	&	NGC4675	&	3.0	&	0.17(003)	&	110.3(02)	&	26.8(04)	&	1.06(001)		&	1.15	&	0.29			\\
98aq	&	NV	&	0.29	&	0	&	NGC3982	&	3.2	&	0.40(004)	&	77.4(01)	&	10.3(01)	&	1.05(000)		&	1.11	&	0.15			\\
98bp	&	NV	&	0.05	&	3	&	NGC6495	&	-4.9	&	0.40(008)	&	119.6(02)	&	53.0(03)	&	1.08(001)		&	1.79	&	0.65			\\
98bu	&	NV	&	-0.84	&	0	&	NGC3368	&	2.1	&	0.22(001)	&	92.5(01)	&	16.7(02)	&	1.07(000)		&	1.03	&	0.21			\\
98co	&	NV	&	-0.05	&	1	&	NGC7131	&	-2.0	&	0.62(007)	&	100.1(05)	&	31.3(04)	&	1.07(000)		&	--	&	0.36			\\
98de	&	91bg	&	-0.29	&	3	&	NGC0252	&	-1.2	&	1.49(024)	&	156.9(09)	&	61.7(08)	&	1.09(001)		&	1.88	&	0.69			\\
98dh	&	NV	&	-0.54	&	2	&	NGC7541	&	4.7	&	0.60(004)	&	121.5(02)	&	24.6(03)	&	1.19(001)		&	1.17	&	0.22			\\
98dk	&	HV	&	-0.1	&	2	&	UGC00139	&	5.2	&	0.22(002)	&	102.8(01)	&	16.3(02)	&	1.24(000)		&	1.05	&	0.15			\\
98dx	&	NV	&	-0.78	&	5	&	UGC11149	&	--	&	0.82(008)	&	110.1(17)	&	34.8(15)	&	1.18(002)		&	1.32	&	0.48			\\
98ef	&	HV	&	1.31	&	2	&	UGC00646	&	2.5	&	0.14(001)	&	123.5(05)	&	11.1(04)	&	1.27(001)		&	1.27	&	0.14			\\
98eg	&	NV	&	-0.85	&	1	&	UGC12133	&	5.8	&	1.13(009)	&	96.2(04)	&	19.7(07)	&	1.07(000)		&	1.14	&	0.23			\\
98es	&	91T	&	-0.48	&	0	&	NGC0632	&	-1.3	&	0.42(005)	&	54.3(03)	&	5.7(05)	&	1.01(000)		&	0.85	&	0.13			\\
98V	    &	NV	&	-0.49	&	0	&	NGC6627	&	3.1	&	0.90(009)	&	80.7(05)	&	20.4(05)	&	1.07(001)		&	0.99	&	0.25			\\
99ac	&	91T	&	-1.47	&	0	&	NGC6063	&	5.8	&	1.00(008)	&	86.0(02)	&	15.1(02)	&	1.02(001)		&	1.23	&	0.23			\\
99cc	&	NV	&	-0.2	&	2	&	NGC6038	&	5.1	&	0.51(005)	&	128.1(08)	&	35.7(08)	&	1.14(003)		&	1.35	&	0.33			\\
99cl	&	HV	&	0.68	&	2	&	NGC4501	&	3.3	&	0.24(002)	&	126.5(02)	&	21.3(09)	&	1.20(000)		&	1.17	&	0.25			\\
99dq	&	91T	&	0.45	&	0	&	NGC0976	&	4.1	&	0.17(002)	&	53.7(02)	&	18.3(04)	&	1.04(001)		&	0.86	&	0.24			\\
99ej	&	NV	&	1.1	&	1	&	NGC0495	&	0.2	&	0.75(008)	&	108.8(03)	&	30.7(03)	&	1.06(001)		&	1.48	&	0.41			\\
99ek	&	NV	&	-0.63	&	1	&	UGC03329	&	4.1	&	0.66(007)	&	110.7(39)	&	29.5(11)	&	1.07(001)		&	1.14	&	0.38			\\
99gd	&	NV	&	1.12	&	1	&	NGC2623	&	2.7	&	0.31(009)	&	104.4(11)	&	26.4(15)	&	1.06(001)		&	1.18	&	0.36			\\
99gp	&	91T	&	0.03	&	0	&	UGC01993	&	3.2	&	0.30(003)	&	44.4(07)	&	3.1(04)	&	1.15(001)		&	0.87	&	0.09			\\
00cp	&	NV	&	-0.56	&	0	&	PGC057064	&	2.6	&	0.29(004)	&	82.8(13)	&	17.5(14)	&	1.23(002)		&	1.09	&	0.3			\\
00cx	&	pec	&	0.43	&	0	&	NGC0524	&	-1.2	&	1.10(010)	&	40.7(02)	&	3.5(01)	&	1.16(001)		&	0.99	&	0.12			\\
00dg	&	NV	&	0.17	&	0	&	PGC000465	&	4.2	&	0.26(003)	&	70.5(06)	&	22.9(06)	&	1.10(002)		&	--	&	0.31			\\
00dk	&	NV	&	0.4	&	1	&	NGC0382	&	-4.8	&	1.39(107)	&	123.7(01)	&	38.4(02)	&	1.09(000)		&	1.62	&	0.45			\\
00dm	&	NV	&	-2	&	1	&	UGC11198	&	2.0	&	0.22(002)	&	107.4(04)	&	28.6(03)	&	1.11(001)		&	1.46	&	0.33			\\
00dn	&	NV	&	-0.95	&	1	&	IC1468	&	-0.6	&	1.70(020)	&	107.5(06)	&	20.9(07)	&	1.04(002)		&	1.04	&	0.22			\\
00fa	&	NV	&	0.36	&	5	&	UGC03770	&	9.8	&	0.39(005)	&	96.9(10)	&	13.2(08)	&	1.14(000)		&	1.00	&	0.19			\\
01ay	&	HV	&	0.34	&	2	&	IC4423	&	4.2	&	0.73(008)	&	155.7(05)	&	11.9(04)	&	1.35(002)		&	0.68	&	0.14			\\
01br	&	HV	&	-0.46	&	2	&	UGC11260	&	1.1	&	0.17(002)	&	102.0(06)	&	16.7(06)	&	1.30(001)		&	1.16	&	0.25			\\
01cp	&	NV	&	0.6	&	1	&	UGC10738	&	4.1	&	1.76(019)	&	81.0(05)	&	5.2(06)	&	1.06(002)		&	0.88	&	0.13			\\
01da	&	NV	&	-0.04	&	2	&	NGC7780	&	2.0	&	0.58(015)	&	113.9(04)	&	27.8(04)	&	1.15(000)		&	1.12	&	0.34			\\
01en	&	HV	&	0.39	&	2	&	NGC0523	&	4.2	&	0.46(007)	&	138.3(04)	&	11.0(03)	&	1.27(001)		&	1.12	&	0.11			\\
01ep	&	NV	&	0.43	&	1	&	NGC1699	&	3.1	&	0.62(012)	&	113.1(03)	&	33.1(03)	&	1.05(001)		&	1.30	&	0.33			\\
01ex	&	NV	&	-2.1	&	1	&	UGC03595	&	3.0	&	0.14(003)	&	115.0(07)	&	54.0(11)	&	0.96(000)		&	1.56	&	0.66			\\
01fe	&	NV	&	0.31	&	0	&	UGC05129	&	1.1	&	0.37(004)	&	70.7(02)	&	20.4(03)	&	1.09(001)		&	1.00	&	0.11			\\
01fh	&	NV	&	-1.7	&	0	&	PGC066592	&	9.0	&	0.17(007)	&	96.9(14)	&	38.3(15)	&	1.09(000)		&	1.51	&	0.41			\\
01N	    &	HV	&	0.66	&	2	&	NGC3327	&	3.1	&	0.12(001)	&	116.2(10)	&	17.3(09)	&	1.31(002)		&	--	&	0.38			\\
02bf	&	HV	&	1.82	&	2	&	PGC029953	&	3.0	&	0.13(002)	&	140.2(05)	&	9.3(04)	&	1.48(000)		&	1.12	&	0.12			\\
02bo	&	HV	&	-1.83	&	2	&	NGC3190	&	0.9	&	0.33(002)	&	145.8(03)	&	18.0(06)	&	1.31(001)		&	1.08	&	0.16			\\
02cd	&	HV	&	0.28	&	2	&	NGC6916	&	4.0	&	0.34(004)	&	121.3(09)	&	8.7(07)	&	1.47(000)		&	0.84	&	0.13			\\
02cf	&	91bg	&	-0.8	&	3	&	NGC4786	&	-4.3	&	0.38(003)	&	123.6(03)	&	59.2(04)	&	1.05(000)		&	1.78	&	0.7			\\
02ck	&	NV	&	0.34	&	0	&	UGC10030	&	2.3	&	0.50(004)	&	68.6(07)	&	11.5(06)	&	1.01(000)		&	1.08	&	0.17			\\
02cr	&	NV	&	0.68	&	1	&	NGC5468	&	6.0	&	0.97(006)	&	104.5(02)	&	19.8(02)	&	0.98(001)		&	1.19	&	0.28			\\
02cx	&	pec	&	-1.52	&	4	&	PGC045981	&	5.1	&	0.73(012)	&	34.5(19)	&	23.4(14)	&	0.55(005)		&	1.51	&	0.97			\\
02de	&	NV	&	-0.13	&	0	&	NGC6104	&	3.0	&	0.16(002)	&	86.5(08)	&	17.0(13)	&	1.15(000)		&	0.96	&	0.26			\\
02es	&	91bg	&	1.7	&	4	&	UGC02708	&	-2.0	&	0.99(012)	&	74.8(04)	&	41.1(04)	&	0.60(001)		&	--	&	0.63			\\
02fb	&	91bg	&	0.34	&	3	&	NGC0759	&	-4.8	&	0.63(007)	&	108.2(10)	&	44.4(09)	&	1.05(001)		&	1.77	&	0.46			\\
02fk	&	NV	&	-1.46	&	0	&	NGC1309	&	3.9	&	0.19(001)	&	76.6(01)	&	16.5(03)	&	0.98(000)		&	1.13	&	0.20			\\
02ha	&	NV	&	-1	&	1	&	NGC6962	&	1.7	&	0.46(003)	&	109.6(02)	&	27.6(03)	&	1.11(001)		&	1.22	&	0.35			\\
02hd	&	NV	&	0.52	&	1	&	PGC024988	&	-2.3	&	0.85(010)	&	111.8(08)	&	26.2(09)	&	1.08(003)		&	1.16	&	0.38			\\
02he	&	HV	&	0	&	2	&	UGC04322	&	-4.9	&	1.06(009)	&	121.9(01)	&	21.8(02)	&	1.23(000)		&	1.44	&	0.26			\\
02hu	&	91T	&	-0.75	&	0	&	PGC008796	&	4.8	&	1.16(019)	&	75.1(11)	&	10.9(10)	&	0.94(002)		&	1.05	&	0.22			\\
02jy	&	NV	&	0.12	&	0	&	NGC0477	&	5.0	&	1.34(016)	&	87.4(07)	&	2.0(05)	&	1.07(001)		&	0.88	&	0.11			\\
03cg	&	NV	&	0.21	&	0	&	NGC3169	&	1.2	&	0.17(002)	&	94.9(10)	&	19.4(16)	&	1.11(001)		&	1.26	&	0.26			\\
03ch	&	NV	&	-0.17	&	1	&	UGC03787	&	-3.0	&	0.60(010)	&	104.9(13)	&	22.6(12)	&	1.09(005)		&	1.22	&	0.25			\\
03cq	&	NV	&	0.22	&	2	&	NGC3978	&	3.8	&	0.63(009)	&	129.5(16)	&	26.6(15)	&	1.09(001)		&	1.20	&	0.38			\\
03du	&	NV	&	-0.7	&	0	&	UGC09391	&	8.1	&	0.58(007)	&	83.1(12)	&	9.7(01)	&	1.04(000)		&	1.07	&	0.15			\\
03gq	&	pec	&	-0.61	&	4	&	NGC7407	&	4.7	&	0.28(003)	&	38.0(00)	&	49.7(13)	&	0.56(000)		&	1.69	&	0.84			\\
03it	&	NV	&	-0.24	&	5	&	UGC00040	&	3.3	&	0.62(014)	&	100.4(05)	&	19.3(04)	&	1.14(000)		&	1.36	&	0.29			\\
03iv	&	NV	&	0.38	&	1	&	PGC010738	&	-5.0	&	1.39(026)	&	108.9(11)	&	32.4(11)	&	1.08(000)		&	1.65	&	0.33			\\
03W	    &	HV	&	0.35	&	2	&	UGC05234	&	5.4	&	0.12(001)	&	104.7(07)	&	8.6(05)	&	1.30(001)		&	1.14	&	0.10			\\
04at	&	NV	&	0.2	&	1	&	PGC033043	&	3.6	&	1.65(136)	&	92.2(03)	&	10.5(03)	&	1.04(001)		&	1.05	&	0.19			\\
04ef	&	HV	&	0.34	&	2	&	UGC12158	&	3.1	&	0.39(004)	&	131.1(06)	&	30.2(07)	&	1.19(001)		&	1.39	&	0.38			\\
04fu	&	HV	&	2.4	&	2	&	NGC6949	&	5.0	&	0.92(008)	&	135.5(02)	&	20.5(03)	&	1.19(000)		&	1.08	&	0.23			\\
04gs	&	NV	&	-0.31	&	1	&	PGC024286	&	-3.6	&	0.83(013)	&	141.0(07)	&	49.6(08)	&	1.08(009)		&	1.41	&	0.52			\\
05am	&	NV	&	0.25	&	2	&	NGC2811	&	1.1	&	0.46(004)	&	131.4(03)	&	32.6(04)	&	1.20(001)		&	1.30	&	0.40			\\
05bc	&	NV	&	1.97	&	1	&	NGC5698	&	3.1	&	0.26(002)	&	115.9(02)	&	40.4(02)	&	1.07(000)		&	1.32	&	0.45			\\
05bo	&	NV	&	-0.09	&	1	&	NGC4708	&	2.1	&	0.37(003)	&	101.5(03)	&	32.4(04)	&	1.11(002)		&	1.28	&	0.33			\\
05el	&	NV	&	1.13	&	1	&	NGC1819	&	-2.0	&	0.97(008)	&	91.0(02)	&	19.7(03)	&	1.05(000)		&	1.27	&	0.28			\\
05eq	&	91T	&	0.38	&	0	&	PGC011767	&	1.4	&	0.87(008)	&	48.3(02)	&	10.9(03)	&	0.94(000)		&	0.88	&	0.17			\\
05hk	&	pec	&	-0.78	&	4	&	UGC00272	&	6.5	&	1.11(008)	&	56.3(15)	&	21.9(14)	&	0.69(001)		&	1.56	&	0.55			\\
05ki	&	NV	&	1.02	&	6	&	NGC3332	&	-2.7	&	1.84(019)	&	101.8(05)	&	19.9(05)	&	1.09(000)		&	1.41	&	0.29			\\
05M	    &	91T	&	-0.74	&	0	&	NGC2930	&	4.4	&	1.46(028)	&	52.1(05)	&	9.3(05)	&	0.81(001)		&	0.87	&	0.32			\\
05na	&	NV	&	0.36	&	0	&	UGC03634	&	1.0	&	0.43(005)	&	79.4(05)	&	27.7(10)	&	1.03(003)		&	1.09	&	0.30			\\
06ax	&	NV	&	0.3	&	1	&	NGC3663	&	3.9	&	0.95(007)	&	94.3(03)	&	10.0(02)	&	1.00(000)		&	1.06	&	0.20			\\
06az	&	NV	&	-1.03	&	0	&	NGC4172	&	2.0	&	0.19(003)	&	75.9(06)	&	24.1(09)	&	1.07(001)		&	1.29	&	0.32			\\
06br	&	HV	&	0.23	&	2	&	NGC5185	&	3.0	&	0.17(002)	&	109.7(15)	&	19(09)	&	1.29(001)		&	1.12	&	0.33			\\
06bt	&	NV	&	0.33	&	1	&	PGC056443	&	-0.2	&	1.65(027)	&	128.9(06)	&	42.5(06)	&	1.12(001)		&	1.00	&	0.47			\\
06cf	&	NV	&	0.16	&	0	&	UGC06015	&	5.8	&	0.21(003)	&	60.9(14)	&	17.0(14)	&	1.04(000)		&	--	&	0.22			\\
06cq	&	NV	&	1.51	&	1	&	IC4239	&	0.0	&	0.60(007)	&	93.2(06)	&	18.8(08)	&	0.98(001)		&	--	&	0.23			\\
06cs	&	91bg	&	2.34	&	3	&	PGC048783	&	-2.0	&	0.49(005)	&	102.4(05)	&	44.4(06)	&	1.08(002)		&	--	&	0.54			\\
06cz	&	91T	&	-1.03	&	6	&	PGC052882	&	5.9	&	0.63(009)	&	55.6(05)	&	3.5(05)	&	1.18(001)		&	--	&	0.00			\\
06D	    &	NV	&	2.44	&	1	&	PGC043690	&	2.1	&	0.29(003)	&	101.9(01)	&	31.6(01)	&	1.05(000)		&	1.35	&	0.37			\\
06gj	&	NV	&	-0.67	&	1	&	UGC02650	&	2.0	&	0.79(008)	&	121.7(10)	&	49.8(11)	&	1.13(001)		&	1.48	&	0.56			\\
06gr	&	NV	&	-1.74	&	6	&	UGC12071	&	3.1	&	1.23(013)	&	83.8(18)	&	26.6(15)	&	1.16(001)		&	0.81	&	0.23			\\
06kf	&	NV	&	-2.32	&	1	&	UGC02829	&	-2.0	&	0.93(019)	&	117.5(02)	&	32.7(02)	&	1.14(000)		&	1.55	&	0.44			\\
06N	    &	NV	&	0.32	&	0	&	PGC018467	&	-5.0	&	0.19(010)	&	89.7(04)	&	19.8(05)	&	1.08(001)		&	1.50	&	0.29			\\
06ot	&	HV	&	-0.47	&	2	&	ESO544-031	&	1.4	&	0.28(003)	&	165.7(18)	&	31.3(15)	&	1.50(001)		&	0.84	&	0.23			\\
06S	    &	NV	&	0.47	&	0	&	UGC07934	&	1.5	&	0.68(015)	&	62.7(05)	&	6.3(03)	&	1.07(000)		&	0.93	&	0.09			\\
06sr	&	HV	&	-0.98	&	2	&	UGC00014	&	5.6	&	0.64(005)	&	107.9(05)	&	18.5(04)	&	1.19(001)		&	1.24	&	0.23			\\
07A	    &	NV	&	0.21	&	1	&	NGC0105	&	1.7	&	0.45(014)	&	89.6(02)	&	13.1(03)	&	1.05(001)		&	0.95	&	0.19			\\
07af	&	NV	&	0.44	&	1	&	NGC5584	&	5.9	&	0.66(003)	&	106.5(02)	&	21.5(02)	&	1.09(001)		&	1.04	&	0.24			\\
07au	&	NV	&	1.15	&	3	&	UGC03725	&	-3.0	&	1.34(012)	&	139(09)	&	57.8(10)	&	1.08(001)		&	1.69	&	0.58			\\
07ax	&	91bg	&	-0.84	&	0	&	NGC2577	&	-2.9	&	0.21(002)	&	81.6(12)	&	40.9(07)	&	0.92(002)		&	1.87	&	0.60			\\
07ba	&	91bg	&	1.43	&	3	&	UGC09798	&	-0.1	&	0.69(008)	&	121.0(13)	&	58.1(11)	&	0.99(000)		&	1.89	&	0.64			\\
07bc	&	NV	&	0.32	&	1	&	UGC06332	&	1.0	&	1.13(024)	&	102.4(01)	&	32.2(02)	&	1.03(001)		&	1.37	&	0.41			\\
07bd	&	HV	&	-1.3	&	2	&	UGC04455	&	1.0	&	0.40(005)	&	110.7(07)	&	18(06)	&	1.23(002)		&	1.30	&	0.22			\\
07ci	&	NV	&	-1.21	&	2	&	NGC3873	&	-4.9	&	0.39(004)	&	124.3(06)	&	45.3(11)	&	1.18(002)		&	1.60	&	0.42			\\
07co	&	NV	&	0.38	&	2	&	PGC061808	&	--	&	0.64(008)	&	122.3(05)	&	15.6(05)	&	1.14(001)		&	1.16	&	0.16			\\
07cp	&	HV	&	1.2	&	5	&	IC0807	&	-2.9	&	0.27(008)	&	107.9(15)	&	32.0(12)	&	1.19(007)		&	--	&	0.33			\\
07F	    &	NV	&	-1.51	&	0	&	UGC08162	&	5.9	&	0.59(010)	&	81.9(06)	&	15.5(07)	&	1.09(001)		&	0.96	&	0.15			\\
07fb	&	NV	&	0.44	&	6	&	UGC12859	&	4.0	&	0.37(004)	&	119.2(07)	&	35.1(06)	&	1.14(001)		&	--	&	0.45			\\
07hu	&	HV	&	1.14	&	2	&	NGC6261	&	0.0	&	0.29(003)	&	153.6(14)	&	39.1(16)	&	1.31(000)		&	--	&	0.43			\\
07kk	&	NV	&	0.39	&	2	&	UGC02828	&	3.2	&	0.53(007)	&	115.5(11)	&	12.0(07)	&	1.16(002)		&	--	&	0.14			\\
07S	    &	91T	&	-0.77	&	0	&	UGC05378	&	3.1	&	0.39(005)	&	51.3(05)	&	5.8(06)	&	0.96(000)		&	0.94	&	0.15			\\
08A	    &	pec	&	0.03	&	4	&	NGC0634	&	1.1	&	0.73(014)	&	23.7(06)	&	17.6(05)	&	0.74(002)		&	1.28	&	0.63			\\
08ae	&	pec	&	-0.08	&	4	&	IC0577	&	4.8	&	0.64(009)	&	30.0(13)	&	45.5(19)	&	0.84(001)		&	--	&	1.12			\\
08ar	&	NV	&	-0.67	&	0	&	IC3284	&	1.8	&	0.39(006)	&	85.5(06)	&	16.1(06)	&	1.06(001)		&	1.10	&	0.28			\\
08bf	&	NV	&	0.31	&	0	&	NGC4055	&	-5.0	&	1.93(029)	&	81.4(04)	&	10.6(04)	&	1.12(001)		&	1.05	&	0.19			\\
08Q	    &	NV	&	-0.31	&	5	&	NGC0524	&	-1.2	&	1.46(014)	&	95.5(02)	&	20.5(02)	&	1.15(001)		&	1.25	&	0.28			
\enddata
\tablenotetext{a}{The original label from \citet{Wang2009ApJL,Wang2013Sci}.}
\tablenotetext{b}{The phase from the maximum light. We refer to the WISeREP \citep{Yaron_2012_PASP_124_668Y}.}
\tablenotetext{c}{The label from the clustering analysis applied to the UMAP result with $\texttt{n\_neighbors} = 12$.}
\tablenotetext{d}{The morphological type code obtained from HyperLeda.}
\tablenotetext{e}{The values of $\Delta m_{15}$ are taken from \citet{Wang2009ApJL} and the CfA database from \citet{Jha2006AJ_131_527J,Matheson_2008_AJ_135_1598M, Blondin_2012_AJ_143_126B}}
\tablenotetext{f}{Numbers in parentheses correspond to $1\sigma$ statistical uncertainties.}
\end{deluxetable*}

%%%%%%%%%%%%%%%%%%%%%%%%%%%%%%%%%%%%%%%%%%%%%%%%%%%%%%%%%%%%%%%%%%%%%%%%%%%%%%%

%%%%%%%%%%%%%%%%%%%%%%%%%%%%%%%%%%%%%%%%%%%%%%%%%%%%%%%%%%%%%%%%%%%%%%%%%%%%%%%

\begin{deluxetable}{llllllc}
\tabletypesize{\scriptsize}
\tablewidth{0pt}
\tablecaption{Results of the two-sample K--S tests. \label{tab:ex2}}
\tablehead{
\colhead{Comparison} & \colhead{$N_1$} & \colhead{$N_2$} & \colhead{$D$} &
\colhead{$p_{\rm raw}$} & \colhead{$p_{\rm Holm}$\tablenotemark{a}} & \colhead{Significance}
}
\startdata
\cutinhead{$R_{\rm sn}/R_{\rm gal}$}
HV  vs. NV1 & 28 & 24 & 0.1429 & 0.9141 & 0.9141 & No  \\
HV  vs. NV2 & 28 & 33 & 0.4686 & 0.0015 & 0.0029 & Yes \\
NV1 vs. NV2 & 24 & 33 & 0.5303 & 0.0004 & 0.0012 & Yes \\
\cutinhead{$\Delta m_{15}$}
HV  vs. NV1 & 25 & 22 & 0.4927 & 0.0041 & 0.0081 & Yes \\
HV  vs. NV2 & 25 & 31 & 0.2529 & 0.2785 & 0.2785 & No  \\
NV1 vs. NV2 & 22 & 31 & 0.5601 & 0.0003 & 0.0009 & Yes \\
\cutinhead{$\mathcal{R}({\rm Si~II})$}
HV  vs. NV1 & 28 & 24 & 0.2798 & 0.2159 & 0.2159 & No  \\
HV  vs. NV2 & 28 & 33 & 0.3755 & 0.0198 & 0.0397 & Yes \\
NV1 vs. NV2 & 24 & 33 & 0.5341 & 0.0004 & 0.0011 & Yes
\enddata
\tablenotetext{a}{The Holm correction is applied independently to the comparisons for each physical quantity.}
\end{deluxetable}
%%%%%%%%%%%%%%%%%%%%%%%%%%%%%%%%%%%%%%%%%%%%%%%%%%%%%%%%%%%%%%%%%%%%%%%%%%%%%%%

\bibliography{manuscript}{}
\bibliographystyle{aasjournalv7}

\end{document}